\documentclass[11pt]{amsart}
\usepackage[margin=1.1in]{geometry}
\usepackage[T1]{fontenc}
\usepackage[utf8]{inputenc}
\usepackage{lmodern}
\usepackage{amsmath,amssymb}
\usepackage{booktabs,array,tabularx}
\usepackage{microtype}
\usepackage{natbib}
\setcitestyle{aysep={}}
\usepackage{enumitem}
\usepackage{placeins}
\usepackage{subcaption}
\usepackage{graphicx}
\usepackage{xcolor}
\usepackage{tikz}
\usetikzlibrary{arrows.meta,fit,backgrounds,positioning,calc}
\usepackage[hidelinks]{hyperref}

\newcommand{\Prb}{\mathbb{P}}
\newcommand{\Lscore}{\mathcal{L}}
\makeatletter
\def\paragraph{\@startsection{paragraph}{4}\z@{.5\baselineskip}{-\fontdimen2\font}{\normalfont\itshape}}
\makeatother
\newcommand{\alttext}[1]{}
\title{State-Conditional Trading Behavior Across Onchain Execution Identities}

\author{Wen-Ting Wang}
\address{Wen-Ting Wang \newline
Institute of Statistics, \newline
National Chung Hsing University \newline
145 Xingda Rd., South Dist., Taichung City 402202, Taiwan \newline
ORCID: 0000-0003-3051-7302
}
\email{egpivo@gmail.com}

\author{Shen-Ning Tung}
\address{Shen-Ning Tung (corresponding author) \newline
Department of Mathematics, \newline
National Tsing Hua University \newline
No. 101, Sec. 2, Guangfu Rd., Hsinchu, Taiwan \newline
ORCID: 0000-0002-4646-3575
}
\email{tung@math.nthu.edu.tw}

\date{December 24, 2026}

\begin{document}

\begin{abstract}
Uniswap~v3 swaps are signed by addresses whose trades can be followed over time. If addresses respond differently to market conditions, modeling this should improve order-flow forecasts. Two models give each address its own propensity to buy; one shares the response to the lagged market state, the other varies it by latent class. The class model improves held-out log score by 0.108 nats per swap in the development pool and passes a pre-specified test in three of four overlapping pools. Responses differ across addresses, although an exploratory rule based on past trading recovers most of the gain in three pools.

\end{abstract}

\maketitle

\section*{Introduction}\addcontentsline{toc}{section}{Introduction}

On a decentralized exchange, traders swap one token for another against a pool of tokens whose price is set by a formula rather than by an order book. Such pools are called automated market makers \citep{mohan2022automated,lehar2025decentralized}. Every swap is recorded on chain together with the address that signed it, so the trades of an individual signing address can be followed over time. This paper asks whether signing addresses differ only in how often they buy, or also in how the direction of their trades responds to market conditions, and whether allowing for that difference improves the prediction of a swap's direction.

The question matters because the order flow a pool receives may depend on who is trading as well as on prices. At the same measured price gap between the pool and a centralized exchange, swaps signed by different addresses may differ in how often they buy ETH. As the mix of active addresses changes, a pool may then receive a different mix of buys and sells even at a similar gap. Suppose ETH trades in a pool at a premium to its exchange price, and some addresses are much more likely than others to sell ETH into the pool. Those addresses may sell more often whatever the market looks like, they may happen to trade when the premium is large, or their direction may \emph{respond} more strongly to the premium. The first is a difference in an address's usual propensity to buy; the third is a difference in its response to the market. Average buy rates across addresses do not separate the two. We do not try to identify which explanation holds for a given address. Instead we ask whether allowing responses to differ across addresses improves the prediction of swap direction after accounting for each address's own buy propensity and a shared response to the market state.

The price gap is a natural place to look for such differences. We call a swap \emph{gap-closing} if it buys ETH when the pool price is below the exchange reference price, or sells ETH when the pool price is above it; such a trade would move the pool price toward the exchange price as measured before the swap. Because the gap is measured with a lag, the label describes the direction of the swap relative to that measured gap, not its effect on prices at execution. In our development pool, some addresses close the gap in almost all of their swaps at large gaps, while most do so about half the time (Section~\ref{sec:data}).

To test whether these differences improve prediction, we compare two models of the probability that a swap buys ETH, estimated on executed swaps on Uniswap~v3 \citep{adams2021uniswap} by repeat signing addresses. Both give every address its own intercept, which absorbs differences in how often addresses buy. The \emph{shared-response model} lets the market state affect every address in the same way, through a flexible function of the state. The \emph{class model} assigns each address to one of a few latent classes and lets the response to the state differ by class. Both are fitted on an early period, the number of classes is chosen on a middle period, and both are then scored once on the same later swaps. For each held-out swap we take the log of the probability each model gave to the direction actually observed. The \emph{paired gain} is the average difference between the two models over the same swaps, measured in nats per swap; it is positive when the class model gave higher probability to what actually happened. A nat is the unit of a difference in natural logarithms. A gain of $D$ nats per swap therefore means that, as a geometric mean over swaps, the class model gave the observed direction $e^{D}$ times the probability the shared-response model gave it. We then ask how much of any gain an observable grouping reproduces. The \emph{gap-closing rule} marks an address if at least 80\% of its past swaps at large price gaps were gap-closing, given at least 20 such swaps.

The paper relates to three literatures. The first studies order flow on decentralized exchanges. \citet{dinosse2026deviations} document persistence in the signs of Uniswap~v3 swaps and find that pairs of swaps from different wallets account for most of it. \citet{bai2026herding} shows that this share depends partly on how often consecutive swaps come from the same wallet, and interprets cross-account co-movement, where it is high, largely as a race to trade at the centralized-exchange price. Related work studies pool equilibrium and liquidity provision \citep{lehar2025decentralized,capponi2025liquidity,milionis2022automated,heimbach2023risks} and transaction ordering and extractable value \citep{daian2020flash,zhou2021high,mclaughlin2023large,oz2024who}. These studies characterize flow in aggregate or by mechanism. We instead predict the direction of individual swaps from the market state and the signing address.

Grouping by address connects the paper to a second literature, which groups traders or orders by behavior. \citet{cont2023analysis} cluster client order flow in limit order markets, and \citet{zhang2026clusterlob} cluster individual order-book events to construct trading signals. Our grouping is defined by how direction responds to the state, not by order characteristics, and it is judged by out-of-sample prediction against a shared response that keeps address intercepts.

The groups themselves are latent, which places the model in a third literature on discrete heterogeneity. Latent classes have long been used to let choice responses vary across individuals \citep{mcfadden2000mixed,greene2003latent}. \citet{bonhomme2015grouped} estimate group-specific patterns in panel data with group membership learned from the data, and \citet{bonhomme2022discretizing} show how discrete groups can approximate continuous heterogeneity. Our model is a latent-class logit with Gaussian penalties, estimated by penalized marginal likelihood. Unlike latent Dirichlet allocation \citep{blei2003latent}, in which each word of a document may come from a different topic, every swap of an address follows the same class, as in a mixture model that assigns each document a single topic.

\paragraph{Contribution.} Our contribution is an empirical test organized by a Bayesian graphical model of address-level response heterogeneity. The model separates an address's persistent propensity to buy from a latent class that sets its response to the market state. Gaussian priors shrink the address intercepts toward a common level and each class's departure from the shared response toward zero. We sum out the classes exactly and estimate the model by penalized marginal maximum likelihood, a deliberate choice for a predictive comparison. Full posterior inference is a possible extension that we do not pursue. A chronological comparison asks whether the class responses improve prediction of swap direction beyond the propensities and a flexible shared response. The number of classes is chosen for prediction, not read as a count of trader types. The main test was specified before test-period outcomes were scored under the present evaluation protocol, and it was replicated in further pools. Exploratory comparisons with observable groupings then ask what the classes capture. We report five findings, each with its qualification.
\begin{enumerate}[leftmargin=*,itemsep=2pt]
\item \emph{Responses differ.} In the development pool, USDC/WETH 0.05\%, the class model improves the held-out log score over the shared-response model by 0.108 nats per swap. Averaged geometrically over test swaps, it gives the observed direction about 1.11 times the probability the shared-response model gives it. One class of addresses trades strongly against the price gap; the other barely responds to it.
\item \emph{The result replicates in three of four pools.} With code and rules frozen, the same test passes in WETH/USDT 0.05\%, WETH/USDT 0.01\%, and WETH/USDT 0.30\%. In USDC/WETH 0.30\% no class model met the class-support requirements, so none was scored. In each pool, 94 to 100\% of the test swaps of fitted addresses come from addresses that also have test swaps in another pool, so the passes are not independent confirmations. The gains weight every swap equally. In a post hoc sensitivity analysis that weights each \emph{operator} equally, where an operator is a group of addresses whose trades go mainly to the same non-public contract and which therefore may be run by one entity, a positive gain has a 95\% interval excluding zero only in WETH/USDT 0.01\%. Against the richer shared-response baseline, the development-pool gain is negative, and its interval also excludes zero (Section~\ref{sec:replication}, Table~\ref{tab:eqop}). The swap-weighted gains therefore come mainly from operators with many swaps.
\item \emph{An observable rule explains most of the gain in three pools (exploratory).} The gap-closing rule reproduces 89 to 100\% of the class model's gain in those pools. There, the latent classes are largely a distinction between addresses with a record of gap-closing and the rest.
\item \emph{In WETH/USDT 0.01\%, the rule leaves predictive information unused (exploratory).} The rule reproduces 55\% of the gain. The class model's advantage over it, 0.053 nats per swap, is concentrated among addresses just below the rule's cutoff. This concerns the binary rule only and rests on few operators.
\item \emph{In the same pool, class responses offset each other (exploratory).} The pool contains response profiles of opposite sign. One small class buys ETH more often when ETH is more expensive in the pool than on the exchange, the reverse of the class that trades against the gap, so their contributions to a shared response offset each other. This comes from a separate exploratory analysis of the fitted classes. It describes a pattern and does not identify a mechanism.
\end{enumerate}
Findings 3 to 5 are exploratory: the rule comparison and the follow-up analyses were designed after the test periods had been opened (Section~\ref{sec:eval}).

A cutoff is a coarse summary of an address's history, so we also compared the class model with a smoother summary. It treats each address's gap-closing share as continuous and shrinks short histories toward a pooled value. This was a development exercise in WETH/USDT 0.01\%, on validation data already used to choose the number of classes (Table~\ref{tab:smooth}). Under the pre-specified primary comparison, which weights every swap equally, the class model kept a small advantage of 0.018 nats per validation swap over a summary that varied only the response to the price gap. It showed no clear advantage when the summary let all state responses vary, or when each operator was weighted equally. Whether the latent classes carry predictive information beyond observable trading history therefore remains open, for a later window whose outcomes have not been examined.

Section~\ref{sec:data} describes the data and presents the motivating evidence. Section~\ref{sec:model} sets out the two models and the evaluation design. Section~\ref{sec:results} reports the results, and Section~\ref{sec:conclusion} concludes. Appendix~\ref{app:sample} documents the sample, Appendix~\ref{app:rules} the selection rules and tests, Appendix~\ref{app:status} the chronology, data use, and reproducibility, Appendix~\ref{app:p2} details for WETH/USDT 0.01\%, and Appendix~\ref{app:dependence} dependence between pools and robustness checks.

\paragraph{Funding.} W.-T.~W. is supported by the National Science and Technology Council, Taiwan, under grant NSTC 113-2118-M-005-005-MY2. S.-N.~T. is grateful for the financial support from the National Science and Technology Council of Taiwan under grant 114-2115-M-007-012-MY3, ``Mathematical Foundation of Automated Market Makers.''

\paragraph{Code and data availability.}{\sloppy Code is available at \url{https://github.com/egpivo/onchain-trading-behavior} under the MIT license. The fitted models and stored analysis outputs are available at \url{https://huggingface.co/datasets/onchain-trading-research/onchain-trading-behavior-data} under the CC BY-NC-SA 4.0 license. Raw Ethereum and Binance data and the transaction-level analysis data are not redistributed. The code repository provides scripts to retrieve the raw data and documents which steps and outputs cannot currently be reproduced.\par}

\paragraph{Use of generative AI\@.} S.-N.~T. used OpenAI GPT-6.2 Sol and Claude Opus 5.5 and 5.6 to revise the manuscript and improve its clarity and wording, and reviewed and approved the resulting edits. W.-T.~W. used Claude Opus 5.5, Sonnet 5.5, and Fable 5.2 (Anthropic), through Claude Code, to help write and review analysis code, prepare figures, check reported values against stored outputs, and revise the wording of the manuscript, and reviewed and verified all resulting code, figures, and text. The authors take full responsibility for the content of the paper.
\section{Data and motivating evidence}\label{sec:data}

This section builds the empirical design in four steps. It defines what is observed, a swap and the address that signed it, and which swaps enter the sample. It then describes the market state the models may use to predict a swap's direction and when each variable becomes known. It splits the sample into the periods used to fit, select, and test the models. Finally, it shows why addresses might be expected to respond differently to the same market conditions.

Swap events, the transactions that contain them, and block headers come from Ethereum blockchain records. A block header is the summary record of a block; among other fields, it holds the block's base fee, the fee per unit of gas that every transaction in the block must pay. The records were requested from an Ethereum node through its JSON-RPC interface, the standard way to query a node for blockchain data. Pool state is reconstructed by replaying each pool's events. Exchange prices are one-second closing prices of the ETHUSDT spot pair on the Binance exchange, together with the USDCUSDT pair for the two USDC-quoted pools, taken from the public monthly kline archives distributed by Binance Vision (\href{https://data.binance.vision/}{\nolinkurl{data.binance.vision}}). Table~\ref{tab:features} lists the source of each state variable.

\paragraph{Swaps, identities, and direction.} The data are swaps in five Uniswap~v3 pools on Ethereum: USDC/WETH 0.05\% (the development pool), WETH/USDT 0.05\%, WETH/USDT 0.01\%, USDC/WETH 0.30\%, and WETH/USDT 0.30\%. The unit of observation is the first swap of a transaction in a studied pool. Its \emph{identity} is the address that signed the transaction. Its \emph{direction} is one if the swap buys ETH from the pool, that is, if WETH leaves the pool, and zero if it sells ETH. Direction is thus the direction of the flow through the pool in a transaction signed by that address. Orders settled through a solver are excluded; trades through routers and aggregators are kept.

\paragraph{Sample.} The models need enough swaps from each address to learn how it trades, so we study \emph{repeat} addresses, those with at least 30 training-period swaps with a complete market state (defined below). Appendix~\ref{app:sample} gives the full sample flow by pool and period. One fifth of the repeat addresses are withheld from model fitting. They are chosen by a hash of the address, a number computed from the address by a fixed function, so the same address is always assigned the same way. Their swaps are not used to estimate the common parameters or the primary held-out gain, although their training-period states enter the knots, standardization, and collinearity screen of the state (Appendix~\ref{app:rules}). In a pre-specified secondary check, the common parameters are held fixed and each withheld address's intercept and class membership are estimated from its own training and validation swaps before it is scored in the test period. In the development pool, 3.29 million training-period transactions fall to 3.23 million after removing solver-settled orders, 2.91 million with a complete state, and 0.82 million with a verified base fee; 285,791 of these belong to the 1,148 fitted addresses. The test period contributes 116,609 swaps of fitted addresses. The other pools have between 368 and 3,849 fitted addresses.

\paragraph{Scope.} Three features of the data limit what any result here can mean. The identity is a signing address, not a trader: one operator may use many addresses (Section~\ref{sec:replication} groups addresses into operators by their main destination contract), and a router address signs for many users. Only swaps executed on chain are observed, so nothing is learned about trades that were not sent. And when a pool is one hop of a longer route, the direction is that of the flow through the pool, not the sender's end-to-end intent.

With the observations defined, the next question is what the models may use to predict them. Seven variables describe the market before the swap. The central one is the \emph{price gap}: the log of the pool price divided by the exchange reference price, scaled by recent volatility. It is positive when ETH is more expensive in the pool than on the exchange. The other variables are two recent exchange returns, realized volatility, the base fee, and the pool's price impact and its asymmetry.

\paragraph{Timing.} Every variable is known before the swap, so the state never contains the swap itself. Pool variables are taken from the end of the latest block at least 24 seconds before the swap's block, and exchange variables from Binance prices at least 12 seconds before that block. The base fee of the block after the state block is fixed by the state block under EIP-1559, the Ethereum fee rule in force since August 2021, which sets each block's base fee from the base fee and gas use of the block before it. Its value is therefore also known at least 24 seconds ahead. In the development pool, the sample additionally keeps only rows whose base fee could be verified against that next block's header, which appears later: normally one block, about 12 seconds, before the swap's block. When no block was produced in the intervening slot, the next block is the swap's own block; this was the case for 0.18\% of the development pool's fee-verified transactions. The verification is a sample filter, not an input to prediction. Table~\ref{tab:features} gives the source, construction, units, and timing of each variable.

\begin{table}[htbp]
\centering\footnotesize
\caption{State variables. Pool state is the end-of-block state of the latest
block at least 24 seconds before the swap's block. Exchange values are Binance
spot one-second closes; $\tau$ is 12 seconds before the swap's block timestamp,
and $e_u$ and $q_u$ are the last ETHUSDT and USDCUSDT closes before time $u$
(seconds), at most 2 and 5 seconds old. $p_{\mathrm{pool}}$: pool price in the
state block; $p_{\mathrm{ref}}$: exchange reference price, $e_\tau$ in the
USDT-quoted pools and $e_\tau/q_\tau$ in the USDC-quoted pools. $s_{12}$, $s_{48}$:
300-second realized volatility rescaled to 12 and 48 seconds (floor 0.5 basis
points). After this scaling, each variable is clipped at its training 0.5\% and
99.5\% quantiles and standardized by its training median and interquartile range
(further class-term rescaling: Section~\ref{sec:model}). BF: known from the state
block; in USDC/WETH 0.05\% the sample also requires verification against the
next block's header, which appears less than 24 seconds before the swap's block.
A candidate eighth variable, pool depth within one basis point, was dropped in
all five pools by a Spearman screen ($|\rho|>0.90$, training rows).}
\label{tab:features}
\begin{tabularx}{\textwidth}{@{}lp{2.0cm}>{\raggedright\arraybackslash}X>{\raggedright\arraybackslash}p{2.3cm}>{\raggedright\arraybackslash}p{2.6cm}@{}}
\toprule
Variable & Source & Construction & Units & Available\\
\midrule
GAP & Pool, Binance & $10^4\log(p_{\mathrm{pool}}/p_{\mathrm{ref}})/s_{12}$ & unitless, volatility scaled & pool $\ge$24\,s; exchange $\ge$12\,s\\
RS & Binance & $10^4\log(e_{\tau}/e_{\tau-12})/s_{12}$ & unitless, volatility scaled & $\ge$12\,s\\
RM & Binance & $10^4\log(e_{\tau-12}/e_{\tau-60})/s_{48}$ & unitless, volatility scaled & $\ge$24\,s\\
VOL & Binance & $\log$ of 300-s realized volatility of 1-s returns & log bp & $\ge$13\,s\\
BF & Block header & $\log$ base fee (gwei) of the block after the state block, computed under EIP-1559 & log gwei & value $\ge$24\,s\\
IMP & Pool & $\log$ mean buy/sell price impact of a USD 50{,}000 trade, fees excluded & log bp & $\ge$24\,s\\
IMP\_ASYM & Pool & (buy $-$ sell impact)/(buy $+$ sell impact) & $[-1,1]$ & $\ge$24\,s\\
\bottomrule
\end{tabularx}
\end{table}

\paragraph{Periods.} The evaluation is chronological, so the sample is split into three periods: \emph{training}, January 2024 to June 2025; \emph{validation}, July to December 2025; and \emph{test}, January to September 2026. Training and validation together form the \emph{fitting period}. Candidate models are fitted on the training period and selected on the validation period; the selected model is refitted on both, and the test period is used only for scoring (Section~\ref{sec:eval}). All reported analyses use data through September 30, 2026, except the October and November 2026 points of Section~\ref{sec:monthly}, which score those months with the frozen models and no refitting. Later data exports, the limits of the access record, and the timing of that evaluation are described in Appendix~\ref{app:status}.

\paragraph{Gap-closing swaps and the training-period rule.} The motivating evidence classifies swaps by their direction relative to the price gap. A swap is \emph{gap-closing} if it buys ETH when the pool price is below the exchange reference price (a negative gap) or sells ETH when the pool price is above it (a positive gap); such a trade would move the pool price toward the exchange price as measured in the lagged state. The pool price can move between the state block and the swap, so a gap-closing swap need not narrow the gap at execution; the label classifies direction relative to the measured gap. For each address with at least 20 training-period swaps at a \emph{large gap}, a scaled gap of at least one in absolute value, we compute its \emph{past gap-closing share}: the share of those swaps that were gap-closing. The share uses all of the address's training swaps and no validation or test swaps. An address is marked \emph{past gap-closing} if the share is at least 0.8. The same rule, applied to the fitting period, defines the observable comparator of Section~\ref{sec:eval}.

\begin{figure}[t]
\centering
\includegraphics[width=\linewidth]{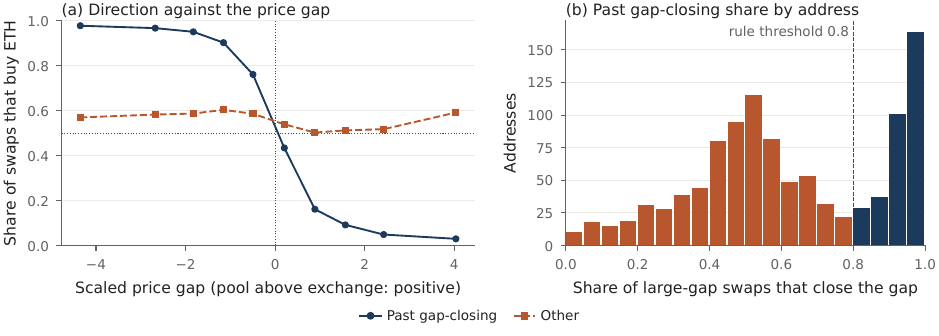}
\caption{USDC/WETH 0.05\%, fitted addresses. Labels are \emph{training-period labels}: they use all training swaps, without the subsampling cap and without validation swaps. An address is ``past gap-closing'' if, among its training swaps with an absolute scaled gap of at least one (at least 20 such swaps), at least 80\% closed the gap; 331 of the 1,063 eligible addresses are. (a) Share of validation-period swaps that buy ETH, by training decile of the scaled price gap, for the 671 fitted addresses with validation swaps: 202 past gap-closing addresses (46,947 validation swaps) and 469 other addresses (33,313). ``Other'' is every fitted address not marked, including addresses with fewer than 20 qualifying training swaps. (b) The past gap-closing share of the 1,063 eligible addresses. These are not the fitting-period labels of the rule comparison (Appendix Table~\ref{tab:origins}), which use capped training and validation swaps. Each procedure marks 331 addresses, and 326 are marked by both. No test-period data are used.}
\alttext{Two panels. Left: line chart of the share of validation-period swaps that buy ETH against the scaled price gap, for 202 past gap-closing addresses and 469 other addresses. The gap-closing line falls from about 0.98 at the most negative gap to about 0.03 at the most positive gap; the other line stays between about 0.50 and 0.60. Right: histogram of the past gap-closing share for 1,063 eligible addresses, with one mode near 0.5 and a second group above the rule threshold of 0.8, marked by a dashed vertical line.}
\label{fig:eda}
\end{figure}

Figure~\ref{fig:eda} uses only the training and validation periods of the development pool. Panel~(b) shows the past gap-closing share of the 1,063 addresses with at least 20 large-gap training swaps. It has two modes: most addresses close the gap about half the time, and a separate group does so almost always; 331 addresses are marked. Panel~(a) then follows the fitted addresses into the validation period. It plots how often each group bought ETH against the gap, for the 202 marked and 469 other fitted addresses with validation swaps; the other group includes addresses with too few large-gap swaps to be labeled. Past gap-closing addresses buy ETH in 98\% of swaps when the pool price is furthest below the exchange price and in 3\% when it is furthest above. The others buy between 50 and 60\% of the time at every gap.

The figure motivates the comparison but does not test it: aggregated curves can differ between groups through address intercepts alone, and the split is made by hand. It suggests that responses to the gap may differ across addresses. That is the comparison of Section~\ref{sec:model}: a model in which every address has its own intercept and a shared response, against one in which the response may also differ across latent classes learned from the data.

\section{Statistical framework and evaluation}\label{sec:model}

This section explains how the two models predict the direction of a swap and how they are compared. Both condition on the market state observed before the swap and give each signing address its own intercept, a persistent propensity to buy. They differ only in whether the response to the state is shared by all addresses or differs across latent classes; keeping the two apart isolates a difference in responses on the log-odds scale. We fix notation, specify each model, then describe the evaluation.

\paragraph{Notation.} The main symbols are listed below. Indices and data come first, then the quantities that the class model adds.
\begin{center}\small
\begin{tabular}{@{}l p{0.78\linewidth}@{}}
\toprule
Symbol & Meaning\\
\midrule
$o=1,\dots,O$ & signing address\\
$t$; $\mathcal T_o$ & swap of address $o$; the address's fitting-period swaps used for estimation\\
$A_{ot}\in\{0,1\}$ & direction: one if the swap buys ETH, zero if it sells ETH\\
$s_{ot}$ & market state before the swap: the seven variables of Table~\ref{tab:features}, clipped and scaled by their training median and interquartile range\\
$x_{ot}$; $\bar x_o$ & $s_{ot}$ with each variable divided by its training standard deviation; the address's mean of $x_{ot}$ over its fitting-period swaps\\
$\alpha_o$ & address intercept: the address's baseline tendency to buy\\
$z_o\in\{1,\dots,K\}$ & latent class of address $o$, not observed\\
$\pi_k$ & class probability: the expected share of addresses in class $k$\\
$\sigma(u)$ & logistic function $1/(1+e^{-u})$, which turns log odds into a probability\\
\bottomrule
\end{tabular}
\end{center}

\subsection{Shared-response baseline}
The baseline is a logistic regression \citep[Section~4.3.2]{bishop2006pattern} in which every address has its own tendency to buy and the market state moves the log odds of buying in the same way for every address. Its linear predictor is
\begin{equation}
\eta^{(0)}_{ot}=\gamma+\alpha_{o}+b(s_{ot}),\qquad b(s)=B(s)^{\mathsf T}\beta ,
\label{eq:baseline}
\end{equation}
so that the probability that the swap buys ETH is $\sigma(\eta^{(0)}_{ot})$. Here $\gamma$ is a common constant; $\alpha_o$ is the address-specific intercept, which shifts its baseline log odds of buying; and $b$ is one response to the state for all addresses, built from an additive natural cubic spline basis $B$ in the state variables with coefficients $\beta$. The spline lets the response to each variable bend, for example to flatten at large gaps, without imposing a functional form. The intuition is that of a market in which addresses differ in how often they buy but react alike to the same conditions: the model allows the first difference, through $\alpha_o$, and rules out the second.

\subsection{Latent-class model}
The class model keeps everything in the baseline and adds one element: each address belongs to one of $K$ latent classes, and each class has its own linear response to the state on top of the shared one. A class is a \emph{response profile}, a group of addresses whose direction moves with the state in a similar way. The class of an address is not observed. Each address has a single class, $z_o$, which applies to all of its swaps, and the model infers it from the address's past swaps as a set of membership probabilities rather than a hard assignment. Class probabilities are $\pi_k=e^{\rho_k}/\sum_le^{\rho_l}$ for class logits $\rho$. The model is a latent-class logit \citep{greene2003latent}, a finite mixture in which every component shares the address intercepts and the shared response.

The $K$ classes are a finite representation of how responses are distributed across addresses. Responses may vary more finely than $K$ profiles allow; $K$ is the number of profiles the data support for prediction under our selection rules, not a count of trader types or strategies.

The class terms use the rescaled state $x_{ot}$ and the address's centering point $\bar x_o$. For an address in class $k$, the linear predictor is
\begin{equation}
\eta^{(1)}_{ot}(k)=\eta^{(0)}_{ot}+\tilde g_k^{\mathsf T}\,(x_{ot}-\bar x_o),
\label{eq:latent}
\end{equation}
where $\tilde g_k$ is the vector of class-$k$ slopes. Because the class term has no intercept and acts on the state centered within the address, it is zero at the address's centering point $\bar x_o$ and averages to zero on the log-odds scale over the fitting-period swaps used to compute $\bar x_o$. At a state whose rescaled value equals $\bar x_o$, the log odds of buying are therefore $\gamma+\alpha_o+b(s)$ in both models, and the class term adds only a difference in slopes. Because the logistic link is nonlinear, different slopes can still change an address's mean predicted probability of buying; the comparison between \eqref{eq:baseline} and \eqref{eq:latent} isolates a difference in responses on the log-odds scale, not a difference in predicted buy rates.

\paragraph{Generative process.} The class model describes how the direction of each observed swap is generated, given the swap's state. It takes the swaps and their states as given and does not describe whether or when an address trades. For each address $o$,
\begin{equation}
z_o\sim\mathrm{Categorical}(\pi),\qquad
A_{ot}\mid z_o=k\;\sim\;\mathrm{Bernoulli}\bigl(\sigma(\eta^{(1)}_{ot}(k))\bigr),\quad t\in\mathcal T_o,
\label{eq:gen}
\end{equation}
independently across swaps given $z_o$ and the parameters; each pool is modeled separately. The class is drawn once and kept, so every swap of an address follows the same response. $\mathcal T_o$ is the address's swaps in the fitting period, subsampled to at most 500 per calendar month (Appendix~\ref{app:rules}). The baseline is the same process without $z_o$, with $\eta^{(0)}_{ot}$ in place of $\eta^{(1)}_{ot}(k)$.

\begin{figure}[t]
\centering
\begin{tikzpicture}[x=0.9cm,y=0.9cm,
  rv/.style={circle,draw=black,thick,minimum size=9mm,inner sep=0pt,font=\small},
  obs/.style={rv,fill=black!15},
  fixd/.style={circle,fill=black,inner sep=0pt,minimum size=4pt},
  edge/.style={-{Latex[length=2mm]},semithick},
  plate/.style={draw=black!60,rounded corners=2pt,inner sep=0pt},
  plab/.style={font=\scriptsize,anchor=south east,inner sep=3pt}]
\node[fixd,label={[font=\small]above:$\lambda_b$}] (lb) at (0,3.9) {};
\node[fixd,label={[font=\small]above:$\lambda_\alpha$}] (la) at (2.6,3.9) {};
\node[fixd,label={[font=\small]above:$\pi$}] (pi) at (4.6,3.9) {};
\node[fixd,label={[font=\small]above:$\lambda_\Delta$}] (ld) at (7.0,3.9) {};
\node[fixd,label={[font=\small]left:$\gamma$}] (ga) at (0.2,1.5) {};
\node[rv] (be) at (0,2.6) {$\beta$};
\node[rv] (al) at (2.6,2.6) {$\alpha_o$};
\node[rv,dashed] (z) at (4.6,2.6) {$z_o$};
\node[rv,dashed] (g) at (7.0,2.6) {$\tilde g_k$};
\node[obs] (s) at (2.0,0) {$s_{ot}$};
\node[obs] (A) at (3.8,0) {$A_{ot}$};
\draw[edge] (lb) -- (be);
\draw[edge] (la) -- (al);
\draw[edge,dashed] (pi) -- (z);
\draw[edge,dashed] (ld) -- (g);
\draw[edge] (be) -- (A);
\draw[edge] (ga) -- (A);
\draw[edge] (al) -- (A);
\draw[edge] (s) -- (A);
\draw[edge,dashed] (z) -- (A);
\draw[edge,dashed] (g) -- (A);
\begin{scope}[on background layer]
\node[plate,fit={(1.4,-0.95) (4.45,0.65)}] (pt) {};
\node[plate,fit={(1.1,-1.4) (5.25,3.25)}] (po) {};
\node[plate,fit={(6.1,1.5) (8.6,3.25)}] (pk) {};
\end{scope}
\node[plab] at (pt.south east) {$t\in\mathcal T_o$};
\node[plab] at (po.south east) {$o=1,\dots,O$};
\node[plab] at (pk.south east) {$k=1,\dots,K$};
\end{tikzpicture}
\caption{Graphical model of the class model. Circles: random quantities, with Gaussian priors of precision $\lambda$ on $\beta$, $\alpha_o$, and $\tilde g_k$; shaded: observed. Dots: fixed precisions, and $\gamma$ and $\pi$ (unpenalized). The state $s_{ot}$ is conditioned on, not generated. Dashed: absent from the shared-response baseline.}
\alttext{Directed graph. Observed swap direction $A_{ot}$ receives arrows from the observed state $s_{ot}$, the spline coefficients $\beta$, the constant $\gamma$, the address intercept $\alpha_o$, the latent class $z_o$, and the class slopes $\tilde g_k$. Precisions $\lambda_b$, $\lambda_\alpha$, and $\lambda_\Delta$ point to $\beta$, $\alpha_o$, and $\tilde g_k$, and class probabilities $\pi$ point to $z_o$. A swap plate is nested inside an address plate; a separate class plate holds $\tilde g_k$. Elements absent from the baseline are dashed.}
\label{fig:model}
\end{figure}
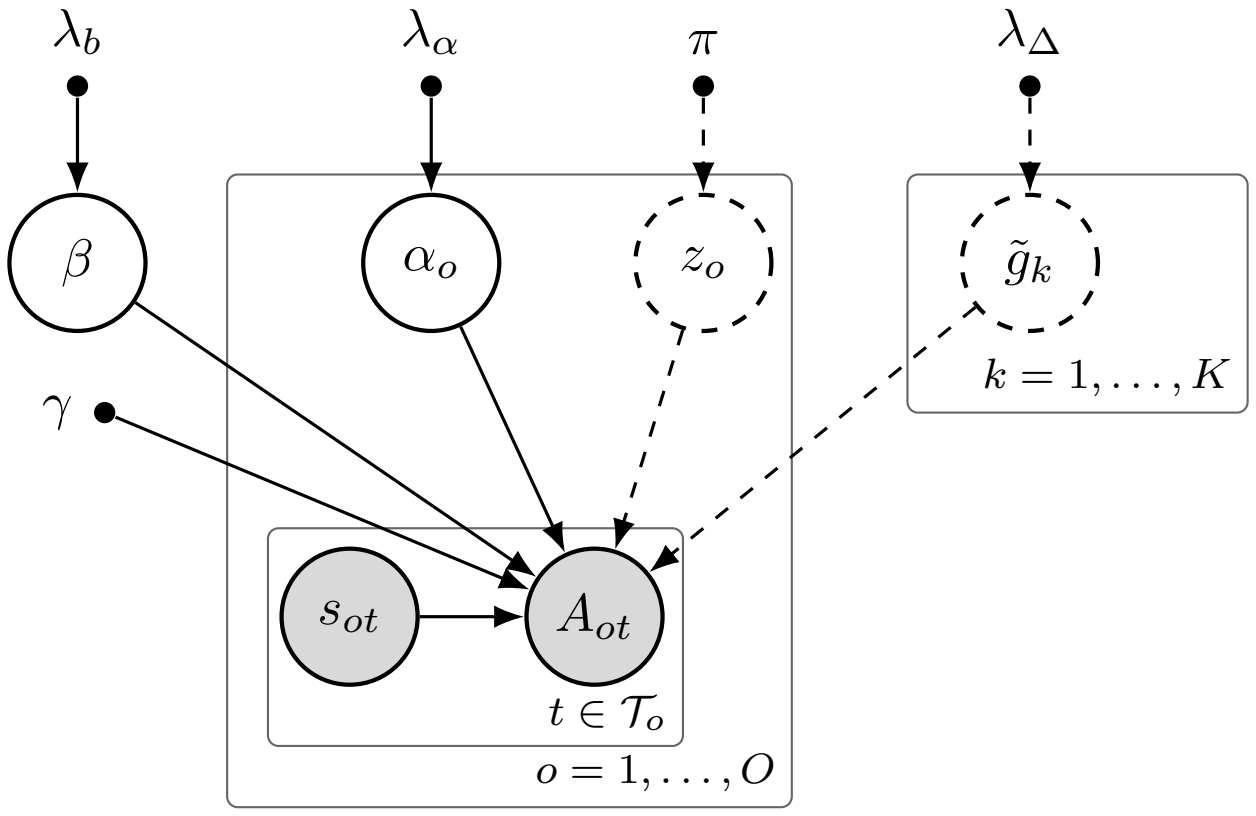

The figure draws \eqref{eq:gen} as a graphical model with nested plates \citep[Section~6.4.1]{koller2009probabilistic}. A plate is a box whose contents are repeated once for each value of its index. The swap plate is nested inside the address plate, so every swap of an address shares its intercept $\alpha_o$ (its baseline tendency to buy) and its class $z_o$ (its response to the state). The class plate lies outside the address plate because each slope vector $\tilde g_k$ is shared by all addresses in class $k$.

Three operations are kept apart: estimating the class profiles and shared parameters for a candidate model, choosing the number of classes on validation data (Section~\ref{sec:eval}), and computing each address's class probabilities from its fitting-period swaps after the refit. Those probabilities then weight the class predictions for a later swap.

\paragraph{Priors and estimation.} The intercepts, spline coefficients, and raw class slopes have independent Gaussian priors,
\begin{equation*}
\alpha_o\sim\mathcal N(0,\lambda_\alpha^{-1}),\qquad\beta_j\sim\mathcal N(0,\lambda_b^{-1}),\qquad\tilde g_{kj}\sim\mathcal N(0,\lambda_\Delta^{-1}),
\end{equation*}
while $\gamma$ and the class logits $\rho$ are unpenalized. A Gaussian prior acts as a quadratic penalty on the log likelihood \citep[Section~3.3.1]{bishop2006pattern}. The prior on $\alpha_o$ pulls the intercepts of addresses with few swaps toward the common level. The prior on $\tilde g_k$ is centered at zero, where the class model reduces to the baseline, so a class departs from the shared response only as far as the data support. The precisions are fixed, not estimated: $\lambda_b=10^{-3}$ is set in advance, and $\lambda_\alpha$, $\lambda_\Delta$, and $K$ are chosen on validation data (Section~\ref{sec:eval}).

Summing over the class of each address gives the marginal likelihood; adding the Gaussian log priors gives the penalized objective in $\theta=(\gamma,\alpha,\beta,\tilde g,\rho)$:
\begin{equation}
\Lscore(\theta)=\sum_o\log\sum_{k=1}^{K}\pi_k\prod_{t\in\mathcal T_o}\Prb(A_{ot}\mid s_{ot},o,z_o=k;\theta)
-\tfrac{\lambda_\alpha}{2}\|\alpha\|^2-\tfrac{\lambda_b}{2}\|\beta\|^2-\tfrac{\lambda_\Delta}{2}\|\tilde g\|^2 .
\label{eq:likelihood}
\end{equation}
For each address, the first term takes the probability of all its observed directions under each class, averages these probabilities with weights $\pi_k$, and then takes the log; the quadratic terms are the Gaussian log densities, on the scale of the summed log likelihood rather than per swap. The latent classes are summed out exactly; every parameter in $\theta$ is optimized, by L-BFGS-B from six starting values, and the converged fit with the highest value is kept. Because $\gamma$ and $\rho$ carry no prior and a common shift of all $\rho_k$ leaves \eqref{eq:likelihood} unchanged, it is not a normalizable log posterior; we call $\hat\theta$ a penalized marginal maximum likelihood estimate, with the Gaussian penalties acting as regularization tuned for prediction. We use this point estimate because the comparison is predictive. Full posterior inference, for example by Markov chain Monte Carlo or variational methods, is a possible extension that we do not pursue here; it would need proper priors on $\gamma$ and $\rho$, which would also settle the common shift of $\rho$ that the likelihood leaves free.

\paragraph{From fitted model to prediction.} Once the model is fitted, each address's class is inferred from its own history. Given $\hat\theta$, the probability that address $o$ belongs to class $k$, given its fitting-period swaps $A_o=\{A_{ot}\}_{t\in\mathcal T_o}$, follows from Bayes' rule, as for the responsibilities of a mixture model \citep[Section~9.2]{bishop2006pattern}:
\begin{equation}
r_{ok}=\Prb(z_o=k\mid A_o,s_o;\hat\theta)\;\propto\;\hat\pi_k\prod_{t\in\mathcal T_o}\Prb(A_{ot}\mid s_{ot},o,z_o=k;\hat\theta),\qquad\textstyle\sum_kr_{ok}=1.
\label{eq:posterior}
\end{equation}
An address whose past purchases closely tracked the price gap places almost all its weight on the class with the steep gap response; an address with a short or ambiguous history keeps weight on several classes. Memberships, intercepts, and centering points use fitting-period data only and are never updated with held-out outcomes.

A later swap is predicted by averaging the class predictions with these weights:
\begin{equation}
\widehat{\Prb}_{\mathrm{class}}(A_{ot}=a\mid s_{ot},o)=\sum_{k}r_{ok}\,\Prb(A_{ot}=a\mid s_{ot},o,z_o=k;\hat\theta).
\label{eq:predict}
\end{equation}
Both \eqref{eq:posterior} and \eqref{eq:predict} plug in the point estimate $\hat\theta$, averaging over the latent class but not over parameter uncertainty; uncertainty about the gain comes from resampling addresses in the test period.

In words, the forecast for a test swap of address $o$ takes three steps. First, for each class, the model asks how likely the address's past directions were if it had that class's responses. These past swaps are its fitting-period swaps, at most 500 per calendar month. Second, these likelihoods, multiplied by the class probabilities and normalized, give the weights $r_{ok}$. Third, each class gives a buy probability for the new swap's state, and the forecast is their weighted average. The weights are fixed at the end of the fitting period, so a test outcome never informs the prediction of another test swap.

\paragraph{Raw and centered slopes.} For reporting, the class slopes are re-expressed relative to their average. The raw slopes $\tilde g_k$ in \eqref{eq:latent} carry the prior, are estimated, and are used for prediction. Their class average $\bar g=\sum_k\pi_k\tilde g_k$ could equally be counted in $b$, so the split between $b$ and $\tilde g_k$ has no meaning on its own. We report the \emph{centered slope} $g_k=\tilde g_k-\bar g$, with $\sum_k\pi_kg_k=0$, which measures how class $k$ differs from the average class, and the \emph{total response} of class $k$ to state variable $j$,
\begin{equation}
\frac{\partial b(s)}{\partial x_j}+\tilde g_{kj}\;=\;\frac{\partial b(s)}{\partial x_j}+\bar g_j+g_{kj},
\label{eq:total}
\end{equation}
which is the change in the log odds of buying ETH per training standard deviation of that variable.

\subsection{Evaluation}\label{sec:eval}
The evaluation asks whether the class model predicts the direction of new swaps better than the shared-response baseline. The comparison is chronological. Training and validation data are used to fit and select the models. They are then combined for the refit. Test outcomes are held out from selection and refitting and are scored once.
\begin{enumerate}[leftmargin=*,itemsep=1pt]
\item \emph{Training, January 2024 to June 2025.} Every candidate is fitted: the baseline for each intercept precision $\lambda_\alpha\in\{0.3,1,3\}$, and the class model for each $K\in\{2,\dots,5\}$ and class-slope precision $\lambda_\Delta\in\{0.3,3\}$, with $\lambda_b=10^{-3}$.
\item \emph{Validation, July to December 2025.} The candidates are scored. $\lambda_\alpha$ is chosen by the baseline's validation log score. Among admissible class-model candidates, defined below, the selected model is the one with the smallest $K$ whose validation gain is within one standard error of the best.
\item \emph{Refit.} The selected specification is refitted on training and validation together, and memberships, intercepts, and centering points are computed from these fitting-period swaps.
\item \emph{Test, January to September 2026.} Both models are scored once, on the same test swaps. Nothing is refitted, and no test outcome enters any prediction.
\end{enumerate}

\paragraph{Model selection.} A class model is used only if it is \emph{admissible} on validation data. It must improve the validation log score. Every class must be large enough in share, addresses, and effective rows. The fit must be stable across starting values, and memberships must be sufficiently certain (Appendix~\ref{app:rules}). If no candidate is admissible, no class model is selected, and the pool has no held-out class score. A pool without a class score is therefore different from a pool with a low score. Admissibility decides only whether a class model is supported well enough to be used; it says nothing about held-out performance.

\paragraph{The held-out test.} A model's log score on a swap is the log of the probability it gave to the direction actually observed. It is closer to zero when the model was confident and right. The log score is strictly proper: a forecaster maximizes its expected value by reporting its true predictive probabilities \citep{gneiting2007strictly}. The gain of the class model is the mean paired difference over the same test swaps,
\begin{equation}
D=\frac{1}{n}\sum_{(o,t)}\Bigl[\log\widehat{\Prb}_{\mathrm{class}}(A_{ot}\mid s_{ot},o)-\log\widehat{\Prb}_{\mathrm{base}}(A_{ot}\mid s_{ot},o)\Bigr],
\label{eq:gain}
\end{equation}
in nats per swap, where $n$ is the number of test swaps. A gain of $D$ means that, as a geometric mean over swaps, the class model gave the observed directions $e^{D}$ times the probability the baseline gave them. $D_{\mathrm{state}}$ is the same contrast between the baseline and a model with intercepts only; it measures what the shared response to the state adds. Standard errors and bootstrap intervals resample addresses with all their swaps, treating the address as the unit of dependence.

The pre-specified test passes if the lower bound of $D$ is positive and $D$ is large relative to three references: the shared-state gain, simulated data with no response heterogeneity, and a richer shared-response model (Appendix~\ref{app:rules}).
If the test period does not meet a support rule on coarse state cells, the result is inconclusive; the rule was met in every pool with a selected class model. These rules were frozen on October 29, 2026, before test-period outcomes in any pool were scored under the present evaluation protocol. The four further pools were analyzed on November 9 and 10, 2026. Amendments restricted that analysis to direction and left code and rules unchanged (Appendix~\ref{app:status}). The replication passes if the test passes in at least three of the four further pools. Three of them produced held-out class scores; in USDC/WETH 0.30\% no class model was admissible, so none was scored (Section~\ref{sec:results}).

\paragraph{Exploratory comparison with an observable rule.} To interpret the classes, we also fit an \emph{observable-group comparator}: the class model with $z_o$ fixed by a rule instead of inferred. The \emph{gap-closing rule} is the one of Figure~\ref{fig:eda}, applied to the fitting period: it marks an address if at least 80\% of its fitting-period swaps with an absolute scaled gap of at least one closed the gap, given at least 20 such swaps. We call 80\% the \emph{address cutoff}. The rule model uses the same subsampled fitting swaps, penalties, and test swaps as the class model, so the two are compared on matched rows. Its gain as a share of the class model's gain is the \emph{rule share}. A rule share of at least 0.8, the \emph{share-of-gain criterion}, is read as the rule recovering most of the gain. The address cutoff and the share-of-gain criterion are separate quantities. This comparison was designed on November 11, 2026, after the test periods had been opened and the replication analyses run. The gap-closing-rule comparisons and the follow-up analyses in Section~\ref{sec:p2} are exploratory; the pre-specified class-model test against the shared-response baseline remains part of the held-out evaluation.

\section{Empirical results}\label{sec:results}

In the pre-specified held-out test, the class model predicts swap direction better than the shared-response model in the development pool and in three of four replication pools (Sections~\ref{sec:devpool} and~\ref{sec:replication}). In each pool, 94 to 100\% of the test swaps of fitted addresses come from addresses that also have test swaps in another pool, so the replications are not independent. In a post hoc sensitivity check that weights operators equally, a clear positive gain remains only in WETH/USDT 0.01\%. Exploratory comparisons then show that an observable gap-closing rule (Section~\ref{sec:eval}) recovers most of the gain in three pools, while in WETH/USDT 0.01\% it leaves information unused near its cutoff and class responses of opposite sign offset each other (Sections~\ref{sec:rule} and~\ref{sec:p2}). A descriptive monthly breakdown shows that within the test period the gain in WETH/USDT 0.01\% persists but declines, while scored swaps become more concentrated across operators (Section~\ref{sec:monthly}).

\subsection{Responses differ in the development pool}\label{sec:devpool}
\emph{The class model predicts direction better than the shared-response model.} In USDC/WETH 0.05\% the selected model has two classes and improves the held-out log score by $D=0.108$ nats per swap (Table~\ref{tab:main}). As a geometric mean over test swaps, it gives the observed direction $e^{0.108}\approx1.11$ times the probability the baseline gives it (Section~\ref{sec:eval}).

The gain is not small relative to the state information itself: it is 0.60 of what the shared state response adds to intercepts ($D_{\mathrm{state}}=0.180$). Against the richer shared-response model it is smaller, 0.076, with a 95\% interval of 0.064 to 0.086 resampling addresses; the interval resampling operators is in Table~\ref{tab:eqop}. Both intervals come from a later calculation on the same test rows with the frozen model (Appendix~\ref{app:status}). The gain over the shared-response model also holds on addresses withheld from fitting (Table~\ref{tab:otherchecks}).

\begin{figure}[t]
\centering
\includegraphics[width=.52\linewidth]{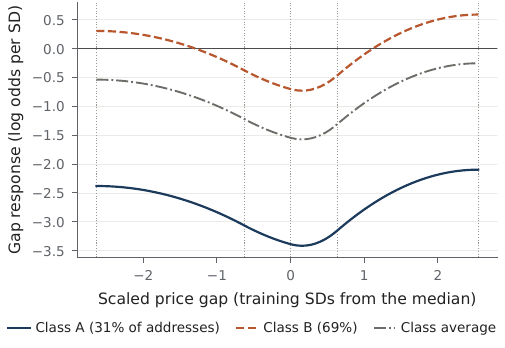}
\caption{USDC/WETH 0.05\%: total response of direction to the price gap by class, from \eqref{eq:total}, along the range of the gap. Vertical lines: spline knots.}
\alttext{Line chart of the gap response in log odds per standard deviation against the scaled price gap. The class A curve (31\% of addresses) lies between about $-3.4$ and $-2.1$, lowest near a zero gap. The class B curve (69\%) lies between about $-0.7$ and $0.6$. A dash-dotted class-average curve lies between them.}
\label{fig:gapresponse}
\end{figure}

The two classes differ in how direction responds to the price gap (Figure~\ref{fig:gapresponse}). Class A, 31\% of addresses, has a strongly negative total response over the whole range (Table~\ref{tab:responses}): these addresses are much less likely to buy ETH when ETH is more expensive in the pool, the side that an arbitrage between the pool and the exchange would take. Class B has a response near zero on average. The pattern matches Figure~\ref{fig:eda}, now estimated without choosing the groups by hand. Because both models give every address its own intercept, this is heterogeneity in market-state responses beyond address-specific intercepts.

The same procedure found no admissible class model for trade size or the priority-fee bid in this pool. The test has little power for these outcomes, so this is an absence of evidence (Appendix~\ref{app:rules}).

\subsection{Replication in three of four pools}\label{sec:replication}
\emph{The pre-specified test passes in three of the four replication pools, but the passes are not independent, and weighting operators equally changes the reading.} With code and rules frozen, the selected class model passes in WETH/USDT 0.05\%, WETH/USDT 0.01\% and WETH/USDT 0.30\% (Table~\ref{tab:main}). In USDC/WETH 0.30\%, all eight candidates improved the validation log score, but each had a class with too little support, so no model was selected or scored (Appendix~\ref{app:rules}). We count this as a failed test because the support requirement was fixed in advance. It is a failure of admissibility, not evidence that a class model would have lost on the test period.

\emph{One condition has almost no force in WETH/USDT 0.01\%.} There the shared state response adds only $D_{\mathrm{state}}=0.0001$ nats per swap over intercepts, so the requirement $D\ge0.10\,D_{\mathrm{state}}$ asks for almost no gain. The pass in this pool rests on the other conditions, including a positive gain over the richer shared-response model (Table~\ref{tab:eqop}).

\emph{The pools share addresses.} In each of the five pools, 94 to 100\% of the test swaps of fitted addresses come from addresses that also have test swaps in another pool (Appendix~\ref{app:dependence}). The replication therefore shows that the finding is stable across pools whose test swaps come mostly from shared addresses, not that it has been confirmed three times independently.

\emph{Clustering by operator leaves the swap-weighted result intact.} Inference by address may overstate precision, because one operator can control many addresses. An operator groups the addresses whose main destination contract in the fitting period is the same non-public contract (Appendix~\ref{app:dependence}). The grouping rests on observed trading, not on verified ownership. In all four pools with a selected class model, the operator-clustered intervals exclude zero, against both the shared-response and the richer shared-response model (Table~\ref{tab:eqop}).

\begin{figure}[t]
\centering
\includegraphics[width=\linewidth]{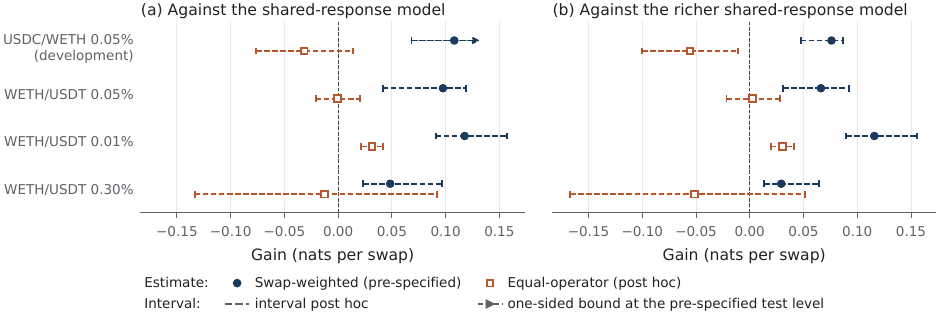}
\caption{Table~\ref{tab:eqop} as a figure. Circles: swap-weighted gains with operator-clustered 95\% intervals; squares: equal-operator gains (post hoc). A filled marker is a pre-specified estimate, a hollow one post hoc. All intervals resample operators and come from later calculations (dashed). Arrow, first row: the operator-clustered one-sided bound, at the level of the pre-specified test but a robustness result, not the pre-specified bound of Table~\ref{tab:main}, which resamples addresses. The two baselines are reported separately and are not comparable with each other; the common scale is for reading magnitudes only.}
\alttext{Two panels, one per baseline, each with four pools. Swap-weighted gains lie above zero in every pool. Equal-operator gains lie near or below zero; only WETH/USDT 0.01\% has an interval above zero, and in the development pool against the richer model the interval lies below zero.}
\label{fig:eqop}
\end{figure}

\emph{Equal-operator weighting changes the interpretation.} Clustering keeps the swap-weighted gain, in which an operator with many swaps counts for more, and changes only how its uncertainty is estimated, allowing for dependence within each operator. The equal-operator gain changes the estimate itself: it averages each operator's mean per-swap gain, so an operator with ten swaps counts as much as one with ten thousand. Table~\ref{tab:eqop} sets the two weightings side by side, and Figure~\ref{fig:eqop} plots them. The equal-operator columns are post hoc sensitivity calculations. Only WETH/USDT 0.01\% has a positive equal-operator gain whose interval excludes zero, against either baseline. In the development pool the equal-operator gain against the richer model is negative, and its interval also excludes zero. In the remaining cells the equal-operator intervals include zero. The swap-weighted gains are therefore carried mainly by operators with many swaps.

\emph{Every pool with an admissible class model has a class that trades against the gap.} Table~\ref{tab:responses} reports the total gap response of each class. Magnitudes are not comparable across pools, because the scaled gap has a different distribution in each and a higher fee widens the band within which trading against the gap is unprofitable.

\begin{table}[t]
\centering\small
\caption{Held-out gain in direction prediction, test period, in nats per swap. $D$: gain of the class model over the shared-response baseline, \eqref{eq:gain}, with standard error and one-sided lower bound. $D_{\mathrm{state}}$: gain of the baseline over intercepts only. Rule: gain of the gap-closing rule as a share of $D$ (exploratory). The first row is the development pool.}
\label{tab:main}
\begin{tabular}{@{}lccccccc@{}}
\toprule
Pool & $K$ & $D$ & SE & Lower & $D_{\mathrm{state}}$ & Test & Rule\\
\midrule
USDC/WETH 0.05\% & 2 & 0.108 & 0.008 & 0.090 & 0.180 & pass & 1.00\\
\midrule
WETH/USDT 0.05\% & 3 & 0.098 & 0.011 & 0.074 & 0.179 & pass & 0.92\\
WETH/USDT 0.01\% & 3 & 0.118 & 0.010 & 0.095 & 0.0001 & pass & 0.55\\
USDC/WETH 0.30\% & --- & --- & --- & --- & 0.374 & fail & ---\\
WETH/USDT 0.30\% & 2 & 0.048 & 0.009 & 0.032 & 0.312 & pass & 0.89\\
\bottomrule
\end{tabular}
\end{table}

\begin{table}[t]
\centering\footnotesize
\caption{Held-out gain of each pool's selected class model under two weighting schemes, test period (January--September 2026), nats per swap. Swap-weighted: every test swap counts once, as in the pre-specified test (Table~\ref{tab:main}); the operator-clustered 95\% interval resamples operators around this same estimate (first row: one-sided bound, note b). Equal-operator: the mean over operators of each operator's mean per-swap gain, with a 95\% interval that resamples operators; a post hoc sensitivity calculation. The WETH/USDT 0.01\% interval against the shared-response model comes from the follow-up analysis of Table~\ref{tab:p2}. The other operator-clustered intervals, and all equal-operator gains, come from later calculations on the stored test rows with the frozen V1 models (Appendix~\ref{app:status}); none is part of the pre-specified test. The two baselines are reported separately and are not comparable with each other.}
\label{tab:eqop}
\setlength{\tabcolsep}{3pt}
\begin{tabular}{@{}lccccc@{}}
\toprule
 & & \multicolumn{2}{c}{Swap-weighted} & \multicolumn{2}{c}{Equal-operator}\\
\cmidrule(lr){3-4}\cmidrule(l){5-6}
Pool & Operators\textsuperscript{a} & Gain & Op.-clustered 95\% int. & Gain (post hoc) & 95\% interval\\
\midrule
\multicolumn{6}{@{}l}{\emph{Class model $-$ shared-response model}}\\
USDC/WETH 0.05\% & 224 & 0.108 & $\ge0.068$\textsuperscript{b} & $-0.032$ & $[-0.076,\ 0.014]$\\
WETH/USDT 0.05\% & 412 & 0.098 & $[0.041,\ 0.119]$ & $-0.0004$\textsuperscript{c} & $[-0.021,\ 0.020]$\\
WETH/USDT 0.01\% & 558 & 0.118 & $[0.091,\ 0.157]$ & $0.032$ & $[0.021,\ 0.042]$\\
WETH/USDT 0.30\% & 78 & 0.048 & $[0.023,\ 0.096]$ & $-0.013$ & $[-0.133,\ 0.092]$\\
\midrule
\multicolumn{6}{@{}l}{\emph{Class model $-$ richer shared-response model}}\\
USDC/WETH 0.05\% & 224 & 0.076 & $[0.047,\ 0.087]$ & $-0.056$ & $[-0.100,\ -0.011]$\\
WETH/USDT 0.05\% & 412 & 0.066 & $[0.031,\ 0.092]$ & $0.003$ & $[-0.022,\ 0.028]$\\
WETH/USDT 0.01\% & 558 & 0.116 & $[0.089,\ 0.155]$ & $0.030$ & $[0.019,\ 0.041]$\\
WETH/USDT 0.30\% & 78 & 0.029 & $[0.013,\ 0.064]$ & $-0.052$ & $[-0.167,\ 0.051]$\\
\bottomrule
\multicolumn{6}{@{}l}{\textsuperscript{a} Operators with scored test swaps.}\\
\multicolumn{6}{@{}l}{\textsuperscript{b} One-sided lower bound at the level of the pre-specified test (Appendix~\ref{app:dependence}).}\\
\multicolumn{6}{@{}l}{\textsuperscript{c} Shown to four decimals; rounded to three it would read $-0.000$.}\\
\end{tabular}
\end{table}

\begin{table}[t]
\centering\small
\caption{Total response of direction to the price gap by class, from \eqref{eq:total}, in log odds of buying ETH per training standard deviation of the scaled gap: at the median gap, and its minimum and maximum over the 1--99\% range of the gap.}
\label{tab:responses}
\begin{tabular}{@{}lcrrrr@{}}
\toprule
Pool & Class & $\pi_k$ & At median & Min & Max\\
\midrule
USDC/WETH 0.05\% & A & 0.31 & $-3.39$ & $-3.41$ & $-2.10$\\
 & B & 0.69 & $-0.70$ & $-0.73$ & $0.59$\\
WETH/USDT 0.05\% & A & 0.18 & $-4.04$ & $-4.09$ & $-2.76$\\
 & B & 0.74 & $-0.81$ & $-0.86$ & $0.47$\\
 & C & 0.08 & $-0.78$ & $-0.82$ & $0.51$\\
WETH/USDT 0.01\% & A & 0.15 & $-1.44$ & $-1.48$ & $-1.18$\\
 & B & 0.78 & $-0.35$ & $-0.38$ & $-0.09$\\
 & C & 0.07 & $0.32$ & $0.28$ & $0.58$\\
WETH/USDT 0.30\% & A & 0.54 & $-9.64$ & $-10.00$ & $-8.67$\\
 & B & 0.46 & $-0.75$ & $-1.10$ & $0.23$\\
\bottomrule
\end{tabular}
\end{table}

\subsection{An observable rule recovers most of the gain}\label{sec:rule}
\emph{In three pools, the latent classes are largely a distinction that can be read off an address's history (exploratory).} To see whether a latent class corresponds to something observable, we replace the classes by the two groups of the gap-closing rule. The rule marks an address if at least 80\% of its fitting-period swaps with an absolute scaled gap of at least one closed the gap, given at least 20 such swaps (Table~\ref{tab:origins}). The rule share in Table~\ref{tab:main} is the rule model's gain as a share of the class model's; the protocol reads a share of at least 0.8, a criterion separate from the 80\% cutoff, as the observable recovering most of the gain.

The rule reproduces the whole gain in the development pool and about nine tenths of it in WETH/USDT 0.05\% and WETH/USDT 0.30\%. In WETH/USDT 0.01\% it reproduces little more than half and does not meet the criterion (Section~\ref{sec:p2}). The overlap is direct: in the development pool, 324 of the 361 addresses in class A are marked by the rule, and 7 of the 787 others are. Grouping addresses by their median trade size reproduces less of the gain, between 0.38 and 0.78. Paired comparisons with intervals were computed only in WETH/USDT 0.01\%; elsewhere only the rule share is available.

The classes are profiles of predictive response, and the rule is itself a summary of past direction and gap, the same information the classes are fitted to. Neither is a ground-truth label of trader type or strategy.

\subsection{The WETH/USDT 0.01\% pool}\label{sec:p2}
This pool differs from the others in two ways. The shared response adds almost nothing over intercepts, while the class model's gain is as large as in the other pools; and the rule reproduces little more than half of that gain (Table~\ref{tab:main}). Its three classes have gap responses of different sign, including a small class C (259 addresses) that is \emph{more} likely to buy ETH when ETH is more expensive in the pool (Table~\ref{tab:responses}). Two follow-up analyses, each specified after the test period had already been scored but before it was computed, and run once on the same test swaps, ask what the classes add beyond the rule. Table~\ref{tab:p2} reports paired differences in log score, with intervals that resample either addresses or \emph{operators}, where addresses sharing a main destination contract are treated as one unit.

\begin{table}[t]
\centering\small
\caption{WETH/USDT 0.01\%, test period. First row: the pre-specified test contrast of Table~\ref{tab:main}; other rows: exploratory comparisons. Paired differences in log score on the same 698,355 test swaps of fitted addresses, in nats per swap. 95\% bootstrap intervals resample the 1,428 fitted addresses with test swaps (of 3,849) or their 558 operators. Shared: shared-response baseline; Rule: gap-closing rule; $K{=}2$, $K{=}3$: class models; size: prior trade size added to every model.}
\label{tab:p2}
\begin{tabular}{@{}lccc@{}}
\toprule
 & & \multicolumn{2}{c}{95\% interval}\\
\cmidrule(l){3-4}
Comparison & Difference & Addresses & Operators\\
\midrule
$K{=}3$ $-$ Shared & 0.118 & $[0.099,\ 0.138]$ & $[0.091,\ 0.157]$\\
Rule $-$ Shared & 0.064 & $[0.030,\ 0.092]$ & $[0.007,\ 0.107]$\\
\midrule
$K{=}3$ $-$ Rule & 0.053 & $[0.027,\ 0.085]$ & $[0.018,\ 0.097]$\\
$K{=}2$ $-$ Rule & 0.042 & $[0.021,\ 0.074]$ & $[0.012,\ 0.086]$\\
$K{=}3$ $-$ $K{=}2$ & 0.011 & $[0.000,\ 0.021]$ & $[-0.002,\ 0.028]$\\
\midrule
$K{=}3$ $-$ Rule, with size & 0.053 & $[0.028,\ 0.083]$ & $[0.018,\ 0.100]$\\
\bottomrule
\end{tabular}
\end{table}

\emph{The rule leaves predictive information unused, mostly just below its cutoff (exploratory).} The three-class model beats the rule by 0.053 nats per swap, and the operator-clustered interval excludes zero (Table~\ref{tab:p2}). Most of this advantage is already present with two classes; the third class adds little, with an operator-clustered interval that includes zero. The advantage is unchanged when the median size of an address's most recent previous swaps is added to every model; other measures of size were not tried.

The same ordering appears in a simpler threshold-based summary. Predicting a purchase when the predicted probability is at least 0.50 is correct for 72.0\% of test swaps under the three-class model, 67.6\% under the rule and 55.1\% under the shared-response model; 54.1\% of test swaps are purchases. The log score remains the evaluation criterion, and accuracy is not a measure of profit. The advantage is over the binary rule only and does not show that the classes carry information beyond observable trading history in general.

The advantage is concentrated near the rule's threshold. The rule leaves 260 addresses of the two-class model's steeper class unmarked (Table~\ref{tab:p2cross}). Of these 260, 149 sit just below the cutoff: they have at least 20 large-gap swaps and a past gap-closing share between 0.70 and 0.80. These near-threshold addresses account for most of the advantage, 0.036 of the 0.053, from 14\% of the test swaps. In the test period they behave much like marked addresses, closing large gaps 76\% of the time against 80\% for marked addresses and 28\% for the remaining unmarked ones. The other 111, 36 with too few large-gap swaps and 75 with a share below 0.70, contribute almost nothing. One operator accounts for 66\% of the near-threshold addresses' test swaps. Because the class model also uses each address's full direction history, estimates the response profiles and keeps uncertain memberships, this decomposition locates the difference by group of addresses without attributing it to the threshold or showing that heterogeneity is continuous.

The advantage per swap grows with the size of the gap (Table~\ref{tab:p2gap}). Swaps with an absolute gap of at least 5 basis points are 28\% of the sample and carry 55\% of the advantage. Since every model predicts direction from the gap, this is where groupings are expected to differ most. A gap above the fee is not a profitable opportunity, because gas, slippage and execution risk are not measured. Within each gap region the effective number of operators behind the advantage is between 4 and 9.

\begin{table}[t]
\centering\small
\caption{WETH/USDT 0.01\%, test period (exploratory). Share of swaps that buy ETH by price gap and class (membership-weighted), and per-swap advantage of the three-class model over the rule. Gap: unscaled $10^4\log(\text{pool price}/\text{exchange price})$, lagged as in Section~\ref{sec:data}; the pool fee is 1 basis point. Classes A, B, and C hold 48\%, 21\%, and 32\% of test swaps.}
\label{tab:p2gap}
\begin{tabular}{@{}lcccccc@{}}
\toprule
 & & \multicolumn{4}{c}{Buy share} & \\
\cmidrule(lr){3-6}
Gap (bp) & Swaps & All & A & B & C & $K{=}3$ $-$ Rule\\
\midrule
$\le-5$ & 0.14 & 0.48 & 0.79 & 0.40 & 0.17 & 0.070\\
$(-5,-2]$ & 0.17 & 0.58 & 0.78 & 0.48 & 0.32 & 0.033\\
$(-2,-1]$ & 0.10 & 0.62 & 0.74 & 0.53 & 0.46 & 0.014\\
$(-1,0)$ & 0.10 & 0.59 & 0.65 & 0.53 & 0.52 & 0.013\\
$(0,1)$ & 0.10 & 0.52 & 0.48 & 0.54 & 0.59 & 0.019\\
$[1,2)$ & 0.09 & 0.48 & 0.36 & 0.53 & 0.65 & 0.034\\
$[2,5)$ & 0.16 & 0.50 & 0.29 & 0.58 & 0.76 & 0.067\\
$\ge5$ & 0.14 & 0.56 & 0.23 & 0.65 & 0.88 & 0.139\\
\bottomrule
\end{tabular}
\end{table}

\emph{Class responses offset each other (exploratory).} Class A mostly buys ETH when the pool price is well below the exchange price and mostly sells it when the pool price is well above; class C does the reverse (Table~\ref{tab:p2gap}). Pooled, the buy share stays between 48 and 62\%. Class C is 7\% of addresses but 32\% of test swaps. The shared model's gain over intercepts is $+0.009$ on class A's swaps and $-0.008$ on class C's, so its near-zero total is a sum of offsetting contributions. This meets a criterion fixed before the analysis (contributions of opposite sign and similar size, direction profiles of opposite slope). The analysis does not apportion the remaining 0.017 of the advantage over the rule among classes.

This is a descriptive pattern, not a mechanism. Raw shares do not hold the other state variables fixed (class B's buy share rises with the gap although its fitted response is slightly negative), and the gap is lagged (Section~\ref{sec:data}). Information newer than that state, trading with recent price moves, and routed flow would all produce class C's pattern.

\subsection{Monthly persistence}\label{sec:monthly}
\begin{figure}[t]
\centering
\includegraphics[width=\linewidth,height=0.6\textheight,keepaspectratio]{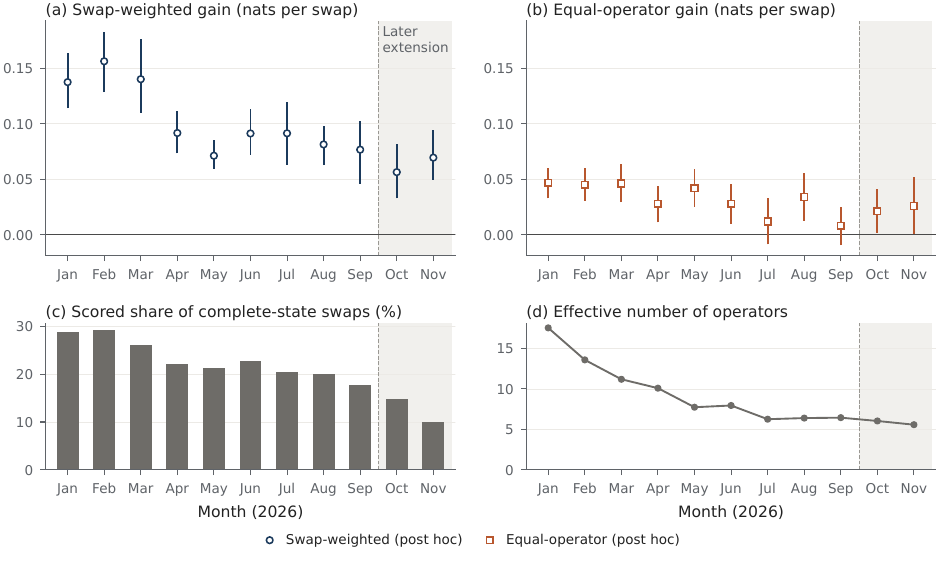}
\caption{Monthly predictive contribution of the frozen V1 model in WETH/USDT 0.01\%, the one pool that meets the V1 support rule in every month. The gain is the class model's log score minus the shared-response model's, in nats per swap, on swaps of V1 fitted addresses with a complete state. (a) Swap-weighted gain: the mean over the month's scored swaps; 95\% intervals resample addresses. (b) Equal-operator gain: the mean over operators of each operator's mean per-swap gain; 95\% intervals resample operators. Intervals use 2,000 bootstrap replicates per month. All values in this figure are later calculations; unlike Figure~\ref{fig:eqop}, line style here carries no status. Panels (a) and (b) share one vertical scale. (c) Scored swaps as a share of the month's complete-state swaps. (d) The effective number of operators, $(\sum_j n_j)^2/\sum_j n_j^2$ over operators $j$ with $n_j$ scored swaps. January to September 2026 is the pre-specified test period. Shaded, after the dashed line: October and November 2026, a later descriptive extension outside the test period (Section~\ref{sec:monthly}).}
\alttext{Four panels in a two-by-two grid over January to November 2026 for one pool. Panels (a) and (b) show monthly gains with intervals, all above zero in (a): higher in January to March, lower and flatter afterwards. Panel (c) shows coverage bars, and panel (d) the effective number of operators, both declining over the year. A dashed line after September and a shaded band mark October and November as a later extension outside the test period.}
\label{fig:monthly}
\end{figure}

\emph{In WETH/USDT 0.01\%, the one pool with support in every month, the swap-weighted gain persists but declines, while scored swaps become more concentrated across operators; the other pools have too few supported months to show a pattern.} Figure~\ref{fig:monthly} scores each calendar month of the pre-specified test period, January to September 2026, with the frozen V1 models: nothing is refitted, and memberships come from each address's fitting-period swaps. A month must meet the V1 support rule (Appendix~\ref{app:rules}) on its own swaps; months that do not are labeled insufficient support and are not treated as results. Months are not independent replications, and no test of a trend was specified.

\emph{WETH/USDT 0.01\%} meets the support rule in all nine test months. The swap-weighted gain is positive in every month, with intervals that exclude zero, but uneven: 0.14 to 0.16 nats per swap from January to March, which hold 54\% of the test swaps, and 0.07 to 0.09 from April to September. The test-period value is therefore pulled up by the first quarter, and September is among the weakest months. The equal-operator gain is smaller and positive in every month; its interval includes zero in July and September. Over the period the scored share of complete-state swaps falls from 29\% to 18\% and the effective number of operators from 18 to 6, so scored swaps became more concentrated, as if spread evenly over 6 operators instead of 18. This design cannot separate a change in behavior from a change in who trades.

\emph{The other pools} have less monthly support. The development pool and WETH/USDT 0.05\% meet the rule in five months, January to April and June, and in those months the gain stays between 0.08 and 0.12. WETH/USDT 0.30\% meets it only in February, and USDC/WETH 0.30\% has no class model.

The below-support months of the first two pools point the other way under equal-operator weighting. They rest on fewer than four effective operators, with the largest holding up to 67\% of scored swaps. Seven of them have enough scored swaps to summarize: May, July and August in the development pool, and May and July to September in WETH/USDT 0.05\%. In all seven the post hoc equal-operator point estimates are negative, from $-0.102$ to $-0.001$, and the development pool's May interval excludes zero. The development pool's September is nearly empty: only 93 of its 215,781 swaps had a complete state with a verified base fee, and just 17, all from fitted addresses, were scored. That pool's monthly evidence therefore effectively ends in August.

\emph{Later temporal extension.} October and November 2026, outside the pre-specified test period, were scored on December 1, 2026, with the same frozen models and support rule, as a descriptive extension (Appendix~\ref{app:status}; shaded in Figure~\ref{fig:monthly}). In WETH/USDT 0.01\%, which meets the rule in both months, the swap-weighted gains of 0.057 and 0.070 keep the sign and lie at or below the April to September level, and the equal-operator gains are 0.021 and 0.026. The scored share of complete-state swaps falls further and the effective number of operators stays near its September level, so the composition caveat applies with more force. WETH/USDT 0.05\% and WETH/USDT 0.30\% are below the support rule in both months. The development pool was not scored, because its frames could not be built with the frozen frame builder (Appendix~\ref{app:status}).

\section{Conclusion}\label{sec:conclusion}

This paper asked whether signing addresses in Uniswap~v3 differ only in how often they buy, or also in how the direction of their swaps responds to market conditions. We compared a model with one shared response with a class model that lets the response differ across latent classes. Both give each address its own intercept, and both were scored on later swaps under rules fixed before test-period outcomes were scored under the present evaluation protocol.

The class model predicted held-out direction better in the development pool, USDC/WETH 0.05\%, and passed the same pre-specified test in three of four further pools. In each pool, 94 to 100\% of the test swaps of fitted addresses come from addresses that also have test swaps in another pool, so the replication shows stability across markets rather than independent confirmation. The gains also weight every swap equally. In a post hoc sensitivity analysis that weights operators equally, a clear positive gain remains only in WETH/USDT 0.01\%; against the richer shared-response baseline, the development-pool gain is negative, with an interval that excludes zero (Table~\ref{tab:eqop}). In exploratory comparisons, a rule based on past gap-closing recovers most of the gain in three pools. In WETH/USDT 0.01\% it recovers little more than half, and classes with opposite responses to the gap offset each other. The estimated responses are associations, not causal effects, and they are not evidence of strategy or profit.

Whether the classes carry information beyond observable trading history remains open. In a development exercise in WETH/USDT 0.01\%, any advantage over smoother summaries of that history was small and depended on the summary and the weighting (Table~\ref{tab:smooth}). The next step is to repeat the comparison on a later window whose outcomes have not been examined, with its interpretation fixed in advance; October and November 2026 cannot serve, because they have already been scored (Section~\ref{sec:monthly}). A model with address-specific slopes would help show whether discrete classes describe the differences better than continuous variation across addresses. Separate tests could distinguish stale information, trading on recent price moves, and routed flow as explanations of the offsetting responses.

\FloatBarrier
\appendix
\appendix

\section{Sample construction}\label{app:sample}
Table~\ref{tab:flow} follows the sample through the rules, and Table~\ref{tab:origins} gives the addresses and the gap-closing rule's coverage.

\paragraph{Fee verification in the development pool.} In the development pool the state must carry a base fee verified against the next block header. Of the rows with a complete state (the Complete column of Table~\ref{tab:flow}), it holds for between 28 and 43\%, depending on the period. Results for that pool therefore hold for this subsample. Relaxing the requirement gives a sample of 5,888 addresses; the gain is then $D=0.128$, and the share of class A falls from 31\% to 14\%. Verification also requires the next block's recorded parent hash to match the block's own hash. A block's hash is a fingerprint computed from its header, and each header records the hash of the block before it, so the match confirms that the two headers belong to consecutive blocks. When the slot after the state block is empty, the next block is the swap's own block, so the fee is verified against the swap's own block header. This case is rare: over training, validation and test it applies to 0.18\% of fee-verified parent transactions (3,003 of 1,630,842) and 0.14\% of those of fitted addresses (678 of 482,660; Table~\ref{tab:flow}).

\paragraph{Coverage by month.} The development pool's sample was built earlier from a separately collected set of block headers, which is incomplete from July 2026, while the pool's trading continues at the earlier level; the other pools were built later from a complete header table and pass the same check on every row. Its test swaps of fitted addresses therefore number 12,281 to 23,152 a month from January to June but 7,679 in July, 8,709 in August, and 17 in September, so its test result rests almost entirely on January to August. In the other pools every row has a verified base fee. The eighth candidate state variable, pool depth within one basis point, is dropped in all five pools for collinearity.

\paragraph{Transactions with several swaps.} Few transactions contain more than one swap in the studied pool, and most of those keep one direction (Table~\ref{tab:multiswap}). The share of swaps in which the pool is an intermediate hop has not been measured.

\begin{table}[htbp]
\centering\small
\caption{Sample flow by pool and period, in parent transactions. Complete: all state variables observed. Fee: base fee verified against the next block header, required only in USDC/WETH 0.05\%. Sample: swaps of fitted addresses; training and validation rows are used for fitting, test rows only for scoring. USDC/WETH 0.30\% rows are listed although no class model was admissible or scored.}
\label{tab:flow}
\begin{tabular}{@{}llrrrrr@{}}
\toprule
Pool & Period & All & Non-solver & Complete & Fee & Sample\\
\midrule
USDC/WETH 0.05\% & Train & 3,294,134 & 3,228,390 & 2,909,640 & 824,108 & 285,791\\
 & Val. & 963,173 & 952,091 & 871,970 & 287,562 & 80,260\\
 & Test & 1,524,149 & 1,511,655 & 1,216,524 & 519,172 & 116,609\\
WETH/USDT 0.05\% & Train & 2,115,684 & 2,086,309 & 1,906,056 & 1,906,056 & 801,591\\
 & Val. & 663,507 & 656,336 & 603,917 & 603,917 & 227,195\\
 & Test & 968,062 & 962,660 & 788,997 & 788,997 & 217,283\\
WETH/USDT 0.01\% & Train & 3,408,076 & 3,333,827 & 2,963,082 & 2,963,082 & 1,414,742\\
 & Val. & 2,843,000 & 2,801,861 & 2,509,176 & 2,509,176 & 917,640\\
 & Test & 3,747,579 & 3,717,732 & 2,895,416 & 2,895,416 & 698,355\\
USDC/WETH 0.30\% & Train & 227,182 & 223,725 & 210,808 & 210,808 & 96,285\\
 & Val. & 116,419 & 115,474 & 106,969 & 106,969 & 35,153\\
 & Test & 156,672 & 156,077 & 129,538 & 129,538 & 53,895\\
WETH/USDT 0.30\% & Train & 390,412 & 387,643 & 360,547 & 360,547 & 129,215\\
 & Val. & 192,984 & 191,661 & 175,897 & 175,897 & 54,235\\
 & Test & 293,162 & 292,323 & 236,146 & 236,146 & 57,185\\
\bottomrule
\end{tabular}
\end{table}

\begin{table}[htbp]
\centering\small
\caption{Addresses by pool. Eligible and Marked are \emph{fitting-period labels} (not the training-period labels of Figure~\ref{fig:eda}; see Appendix~\ref{app:rules}, Rule labels), computed on the fitting-period swaps used for model fitting (January 2024 to December 2025, at most 500 per address and calendar month). Eligible: fitted addresses with at least 20 such swaps with an absolute scaled gap of at least one. Marked: eligible addresses with at least 80\% of those swaps closing the gap; this address cutoff is distinct from the 0.8 share-of-gain criterion (Appendix~\ref{app:status}). Fitted with test swaps: fitted addresses with test-period swaps. USDC/WETH 0.30\% has no scored class model and no rule comparison; why all addresses are eligible in both 0.30\% pools is explained in Appendix~\ref{app:rules}, Rule labels.}
\label{tab:origins}
\begin{tabular}{@{}lrrrrrr@{}}
\toprule
Pool & Repeat & Withheld & Fitted & \begin{tabular}[b]{@{}r@{}}Fitted with\\test swaps\end{tabular} & Eligible & Marked\\
\midrule
USDC/WETH 0.05\% & 1,434 & 286 & 1,148 & 421 & 1,089 & 331\\
WETH/USDT 0.05\% & 3,799 & 759 & 3,040 & 813 & 2,916 & 664\\
WETH/USDT 0.01\% & 4,811 & 962 & 3,849 & 1,428 & 3,451 & 451\\
USDC/WETH 0.30\% & 459 & 91 & 368 & 143 & 368 & 313\\
WETH/USDT 0.30\% & 667 & 133 & 534 & 193 & 534 & 339\\
\bottomrule
\end{tabular}
\end{table}

\begin{table}[htbp]
\centering\small
\caption{Transactions with more than one swap in the studied pool, as a share of all transactions, and the share of those that keep one direction.}
\label{tab:multiswap}
\begin{tabular}{@{}lcc@{}}
\toprule
Pool & More than one swap & Of which one direction\\
\midrule
USDC/WETH 0.05\% & 1.8\% & 76\%\\
WETH/USDT 0.05\% & 1.1\% & 89\%\\
WETH/USDT 0.01\% & 2.3\% & 81\%\\
USDC/WETH 0.30\% & 0.3\% & 70\%\\
WETH/USDT 0.30\% & 0.6\% & 81\%\\
\bottomrule
\end{tabular}
\end{table}

\section{Selection rules and tests}\label{app:rules}
\paragraph{Specification.} $B(s)$ is the spline basis of the shared response in \eqref{eq:baseline}: a set of smooth functions of the state variables whose weighted sum $b(s)=B(s)^{\mathsf T}\beta$ is the response shared by all addresses. $B$ has four degrees of freedom per state variable, knots at the training 1, 25, 50, 75, and 99\% quantiles, and no interactions; its columns are standardized in training. The richer shared-response model adds pre-specified interactions. Knots, standardization, and the collinearity screen are computed from the training-period state values of all eligible rows in the pool, including those of withheld addresses and of addresses with too few swaps to be fitted; no direction value enters them. A row is eligible for direction if it has a complete state and is not a solver-settled order; this row-level requirement is distinct from the address-level eligibility in Table~\ref{tab:origins}. The withheld set is fixed by a hash of the address. Each fit uses at most 500 swaps per address and calendar month, drawn at random with a fixed seed, which limits the weight of the most active addresses; held-out scoring uses all swaps. Fits use L-BFGS-B from six starting values, and the converged fit with the highest value of \eqref{eq:likelihood} is kept. The grid is $K\in\{2,\dots,5\}$ and $\lambda_\Delta\in\{0.3,3\}$; $\lambda_\alpha\in\{0.3,1,3\}$ is chosen by the baseline's validation log score; $\lambda_b=10^{-3}$. A withheld address is predicted with all common parameters fixed, its intercept and membership being estimated from its own training and validation swaps, subsampled to at most 500 per calendar month (UTC) as in fitting.

\paragraph{Admissibility.} Fitted on training and scored on validation, a candidate must have a positive gain; each class must have a share of at least 0.05, at least 30 addresses, and at least 20,000 effective rows ($\sum_or_{ok}n_o$); the two best starts must agree (cosine of class slopes at least 0.80, adjusted Rand index at least 0.60); and the mean of $\max_kr_{ok}$ must be at least 0.70. A candidate is admissible only if, in addition, at least three of its six starts converge. Among the admissible candidates within one standard error of the best validation gain, the selected model has the smallest $K$ and, at that $K$, the larger $\lambda_\Delta$. Both the convergence requirement and the choice of the larger $\lambda_\Delta$ are part of the selection code fixed before test-period scoring; the stored selection records do not record the code version. Neither rule was binding in the stored candidate records: every candidate converged from all six starts, and at the selected $K$ the larger $\lambda_\Delta$ also had the higher validation gain. Table~\ref{tab:grid} shows two pools.

In USDC/WETH 0.30\%, every one of the eight candidates failed for lack of class support. Table~\ref{tab:grid} shows the four with $\lambda_\Delta=3$. The four with $\lambda_\Delta=0.3$ behave the same way. They improved the validation log score, by 0.033, 0.036, 0.043 and 0.042 nats per swap for $K=2$ to 5, and met the class-share, stability and membership-certainty requirements. All four failed the effective-row floor of 20,000: their smallest classes have 11,692, 4,764, 3,105 and 2,092 effective rows for $K=2$ to 5. The candidates with $K=4$ and $K=5$ also failed the address floor of 30, with 28 and 19 addresses in their smallest class.

\paragraph{Selection and refitting.} Candidate models are fitted on training data and scored on validation data. The tuning parameters are chosen from the grid under \emph{Specification} and by the rules under \emph{Admissibility} above. The chosen specification is then refitted on training and validation together, and the test period is scored once. Test swaps enter neither selection nor fitting; after the refit, validation performance is not an independent evaluation.

\paragraph{Rule labels.} The rule comparison uses \emph{fitting-period labels} (Table~\ref{tab:origins}), computed from the same capped training and validation swaps used to fit the class model; Figure~\ref{fig:eda} uses \emph{training-period labels}, computed from all training swaps without the cap and without validation swaps. The two labelings nearly coincide. Of the 1,148 fitted addresses in USDC/WETH 0.05\%, 1,063 are eligible for training-period labels and 1,089 for fitting-period labels. Each procedure marks 331 addresses: 326 are marked by both, and five by each procedure alone. Panel~(a) of Figure~\ref{fig:eda} shows the addresses with at least one validation swap: 202 of the 331 marked and 469 of the other 817, a group that includes fitted addresses with fewer than 20 qualifying training swaps.

In both 0.30\% pools every fitted address is eligible (368 and 534; Table~\ref{tab:origins}). The reason is that the gap is scaled by volatility, not by the fee, so almost all fitting-period swaps there have an absolute scaled gap of at least one: 97.5\% and 96.4\%, against 70.5\% in USDC/WETH 0.05\%.

\paragraph{Test.} The test passes if, on the test period, the one-sided bootstrap lower bound of $D$ at level $0.05/3$, a Bonferroni correction over the three development-pool outcomes (direction, trade size and priority-fee bid), is positive (addresses resampled with all their swaps); $D\ge0.10\,D_{\mathrm{state}}$; $D$ exceeds the largest of 19 values of $D$ from data simulated under the fitted baseline; and the gain over the richer model is positive. In WETH/USDT 0.01\% the second condition has no force, since $D_{\mathrm{state}}$ is near zero. A separate pre-freeze simulation passed 17 complete null datasets through the whole procedure; none passed (95\% upper bound on the false-pass rate 16\%).
If the test-period swaps of fitted addresses do not meet the support rule below, the result is inconclusive. The rule was met in every pool with a selected class model.

\paragraph{State cells.} The support rule and the second test use coarse state cells, not the model's state variables (Table~\ref{tab:features}). A cell combines three variables at the anchor time: the unscaled price gap, $10^4\log(p_{\mathrm{pool}}/p_{\mathrm{ref}})$, split at $\pm5$ and $\pm20$ basis points; the raw 60-second ETHUSDT return, split at $\pm5$ basis points; and the 300-second realized volatility, split at 9.973 and 16.679 basis points. This gives 45 cells. A swap with a missing variable is in no cell. The volatility cutoffs come from the development pool and are used unchanged in every pool (Appendix~\ref{app:status}).

\paragraph{Support rule.} In a sample of swaps, an address is eligible if it has at least 30 swaps. An eligible address's swaps in one cell form a block if there are at least 5 of them. A cell is shared if at least 10 eligible addresses have a block in it, and a swap is supported if its block is in a shared cell. The sample meets the rule if at least half of the eligible addresses' swaps are supported and at least 50 addresses have blocks in three or more shared cells. The monthly analysis applies the rule to each month separately (Section~\ref{sec:monthly}).

\paragraph{Conditional mutual information test.} The second pre-specified test asks whether direction depends on the address within a cell. It uses the supported swaps among test-period swaps that lie in a cell and are not solver-settled orders. The statistic is the conditional mutual information between address and direction given the cell, in nats. Its null distribution permutes address labels within each cell and calendar month (199 permutations). The test passes if the statistic exceeds the null's 99th percentile and its excess over the null mean is at least 2\% of the entropy of direction given the cell. Both conditions must hold in the full sample and again after removing the five addresses with the most supported swaps, with support recalculated. The test passes in all five pools. Because the cells are coarse, it cannot separate differences in levels from differences in responses.

\paragraph{Size and bid.} In the development pool, size has validation gains that are negative or near zero at every $K$; the bid has gains of 0.04 to 0.09, but every candidate fails stability across starts or the effective-row requirement.

\begin{table}[htbp]
\centering\small
\caption{Validation gain of the candidates with $\lambda_\Delta=3$, fitted on training data. Rows and addresses of the smallest class (floors 20,000 and 30). $^{*}$Selected. In WETH/USDT 0.01\%, $K=5$ fails the class-share and stability requirements; in USDC/WETH 0.30\%, every candidate fails the effective-row floor and $K\ge4$ also the address floor.}
\label{tab:grid}
\begin{tabular}{@{}lcccrrc@{}}
\toprule
 & & & & \multicolumn{2}{c}{Smallest class} & \\
\cmidrule(lr){5-6}
Pool & $K$ & Gain & SE & Rows & Addresses & Admissible\\
\midrule
WETH/USDT 0.01\% & 2 & 0.109 & 0.008 & 348,525 & 630 & yes\\
 & 3 & 0.126 & 0.012 & 173,012 & 279 & yes$^{*}$\\
 & 4 & 0.123 & 0.013 & 109,389 & 280 & yes\\
 & 5 & 0.125 & 0.012 & 64,140 & 127 & no\\
\midrule
USDC/WETH 0.30\% & 2 & 0.033 & 0.008 & 11,840 & 97 & no\\
 & 3 & 0.041 & 0.007 & 3,461 & 47 & no\\
 & 4 & 0.042 & 0.007 & 2,882 & 26 & no\\
 & 5 & 0.042 & 0.007 & 2,290 & 17 & no\\
\bottomrule
\end{tabular}
\end{table}

\paragraph{Smooth benchmark.} This development comparison in WETH/USDT 0.01\% asked whether a continuous summary of an address's gap-closing history recovers the information that the cutoff rule (Section~\ref{sec:eval}) discards. Under the pre-specified primary contrast, the class model ($K=3$) minus Smooth-Gap with every swap weighted equally, the class model keeps a small advantage of 0.018 nats per validation swap (Table~\ref{tab:smooth}). It has no clear advantage over Smooth-All, or over either summary under equal-operator weighting, a sensitivity analysis: those intervals include zero. Smooth-Gap improves on the cutoff rule under both weightings. This is development evidence, not confirmation: the validation period had already been used to choose the number of classes and was used again to tune the smooth comparators.

\emph{Design.} The specification was frozen on November 27--28, 2026, before any of its models was fitted. Each address's share of large-gap training swaps that closed the gap was shrunk toward a pooled share by a beta-binomial prior fitted by maximum marginal likelihood. \emph{Smooth-Gap} lets only the price-gap slope vary with this shrunken share, through a natural spline; \emph{Smooth-All} lets all seven state slopes vary with it. Both keep the shared-response model's base and address intercepts, and their spline degrees of freedom (3 to 5) and penalty (0.3 or 3.0) were chosen by validation log-likelihood. Every model was fitted on the capped training rows of the 3,849 fitted addresses (945,867 swaps) and scored on the same uncapped validation swaps of 2,189 addresses, so all contrasts are paired. The operator mapping for equal-operator weighting is built from training and validation destinations; the bootstrap and the masking of test-period outcomes are described under Table~\ref{tab:smooth}.

\begin{table}[htbp]
\centering\small
\caption{Smooth benchmark, WETH/USDT 0.01\% (development evidence). Models fitted on training data; contrasts in nats per validation swap on the same 917,640 validation swaps; test-period outcomes masked. 95\% percentile intervals from 2,000 joint draws resampling 826 operators. Class model: $K=3$. Cutoff rule: Section~\ref{sec:eval}; marked addresses: Table~\ref{tab:origins}.}
\label{tab:smooth}
\begin{tabular}{@{}lcc@{}}
\toprule
Contrast & Swap-weighted & Equal-operator\\
\midrule
Class model $-$ Smooth-Gap (primary) & $0.018$ $[0.006,\ 0.029]$ & $-0.001$ $[-0.007,\ 0.005]$\\
Class model $-$ Smooth-All & $-0.004$ $[-0.011,\ 0.001]$ & $-0.001$ $[-0.006,\ 0.004]$\\
Smooth-Gap $-$ cutoff rule & $0.012$ $[0.002,\ 0.025]$ & $0.014$ $[0.007,\ 0.022]$\\
Class model $-$ cutoff rule & $0.029$ $[0.010,\ 0.051]$ & $0.014$ $[0.006,\ 0.021]$\\
\bottomrule
\end{tabular}
\end{table}

\section{Chronology, data use, and reproducibility}\label{app:status}
\paragraph{The frozen evaluation.} The model specification, the selection rules, and the pre-specified test were frozen on October 29, 2026, before test-period outcomes in any pool were scored under the present evaluation protocol. The frozen analysis input ends at block 26,093,736. The replication pools were scored on November 9 and 10, 2026, under amendments that restrict the analysis to direction and keep code and rules unchanged. For the two 0.30\% pools, that the amendment preceded scoring rests on a local session log, not on a version-controlled record. In USDC/WETH 0.30\%, no class model was admissible, so only the shared-response, intercept-only, and richer models and the conditional mutual-information test were scored. Section~\ref{sec:results} and Appendices~\ref{app:sample}--\ref{app:dependence} use observations through September 30, 2026, except the October and November 2026 points of Section~\ref{sec:monthly}.

\paragraph{Earlier use of the data.} Transactions in the USDC/WETH 0.05\% pool, including those in the later test period, had been examined in earlier exploratory analyses within the research project, including address-level summaries of gap-closing behavior and topic-model representations of transaction behavior.
From October 17 to 21, 2026, exploratory analyses of this pool used its swaps from September 19 to October 16, 2026, and then repeated the analysis on swaps from April and May 2026. Both samples include test-period swaps, and October 1 to 16 is after the cutoff. The analyses examined address-level trade direction in relation to the price gap and compared models with discrete address types. In the April--May replication, three address types predicted gap-closing direction better than a model without address effects and about as well as a model with a separate intercept for each address. The replication used the development pool's test months and differed from the evaluation of Section~\ref{sec:eval} in outcome, sample, and model. According to the freeze records, test-period direction outcomes were not used in fitting or model selection under the present protocol before it was frozen. The test period was therefore reserved for this comparison but was not previously unseen: the development-pool results are an out-of-time evaluation of a frozen procedure, not an independent confirmation of a hypothesis formed without exposure to that period.

\paragraph{State-cell boundaries.} The cell boundaries of Appendix~\ref{app:rules} were fixed on October 28, 2026, the day before the freeze, as a coarse partition for checking support; they were not optimized. The volatility cutoffs are terciles of realized volatility at block starts in the development pool from January 2025 to March 2026, a period that includes the first three test months. No trade or direction variable entered them.
The 5 basis point gap threshold was set on October 20 in the exploratory analyses described above and matches the pool's fee. The configuration of a further exploratory analysis, dated October 22, recorded a fixed gap grid of 5, 10, 20, and 40 basis points and a 5 basis point edge for the 60-second return. Its configuration specifies a data window from January 2025 to March 2026 and notes that gap-closing outcomes in that window had already been examined descriptively. The records do not show why 20 basis points or the return edge was chosen, or whether those results influenced the boundaries.

\paragraph{Data after the cutoff.} Data after the cutoff existed in shared project storage before the test was scored, and some exports were not restricted to the cutoff at the source; the cutoff was applied in later processing. On October 31, 2026, three ad hoc queries were run against an unfiltered export. One displayed six rows of pool price and tick without block numbers or timestamps, so whether they fall after the cutoff is not known; the output of another was not preserved.
The exploratory analyses described above computed trade direction, later price changes, topic models, and latent-class models on development-pool swaps from October 1 to 16, 2026. That work informed the present design in two ways. First, the reference price for the two USDC-quoted pools had compared a USDC price with a USDT price. In the October 20 analysis, which used the first pool swap in each transaction, the USDC/USDT basis widened to about 10 basis points in October 10 to 16, and the share of transactions with an absolute gap above 5 basis points rose to 84.6\%. With the reference corrected to price ETH in USDC through USDCUSDT, the construction of Section~\ref{sec:data}, the share was 30.6\%. Second, the same exploratory work introduced the signed price gap and set its 5 basis point threshold. The records do not show whether the exploratory results influenced the class model or the 80\% address cutoff. Beyond these analyses, the records do not establish every interactive access, so we do not state that no later data were seen.
The frozen evaluation frames contain no rows after September 30, 2026. To the authors' knowledge, outcome information after the cutoff was not used in model fitting, model selection, the choice of the number of classes, or the calculation of the test scores in Sections~\ref{sec:devpool} to~\ref{sec:p2} and Appendices~\ref{app:sample} to~\ref{app:dependence}.

\paragraph{Later analyses.} The comparison with the gap-closing rule follows a protocol dated November 11, 2026. It fixes the address cutoff (at least 80\% of qualifying past swaps closed the gap) and the share-of-gain criterion (a rule share of at least 0.8). The two follow-up analyses of Section~\ref{sec:p2} follow specifications committed on November 17, 2026, each before it was computed. All three are exploratory, because the test period had already been scored. The operator-clustered intervals for WETH/USDT 0.05\% and WETH/USDT 0.30\% in Table~\ref{tab:eqop}, the intervals against the richer model in Section~\ref{sec:replication}, the development-pool intervals, and the monthly decomposition of Figure~\ref{fig:monthly} were computed on December 1 and 2, 2026, from the frozen models and the stored test rows; they reproduce the stored test-period gains and involve no refitting. For the development pool, the first attempt of the December 2 decomposition stopped with an error at 13:00:16 UTC. The run driver was edited at 13:01:15 and the run completed between 13:01:16 and 13:01:53, with the model and scoring code unchanged. The earlier version of the driver was not kept. This retry is separate from the December 1 correction of the scoring script. The December 1--2 intervals and monthly decomposition are sensitivity calculations outside the original test protocol.

\paragraph{October and November 2026.} These months were scored on December 1, 2026, with the frozen models and support rule, after the exports above and before a plan for a smooth benchmark and mechanism tests had been agreed (Section~\ref{sec:monthly}). The evaluation protocol file was not found. A status note recorded on December 1, 2026 says the protocol was frozen before the monthly frames were built and that scoring had yet to begin. The months are therefore a temporal extension of the frozen model, not a prospective confirmation, and can no longer serve as an untouched confirmation window.
The planning notes for the extension do not refer to the exploratory analyses above, and the records do not show whether those analyses influenced the decision to run it or how its results were read.

Before any monthly result was read, rows before October 1, 2026 in the rebuilt frames were checked to be byte-identical to the frozen frames, the scoring code reproduced the stored gains, and the support rule was applied unchanged. A first run stopped with an error in every pool-month and produced no gains, and the script was then corrected; according to a later project note, the support check had used the wrong row mask. Neither the error output nor the earlier version of the script was kept.

The development pool was not scored in these months, because the frozen frame builder has no exchange-reference entry for it and was not changed.

\section{WETH/USDT 0.01\%: follow-up analyses}\label{app:p2}
\paragraph{Populations and rows.} Two populations are used here. The \emph{fitted population} is the 3,849 fitted addresses, described on the fitting period (Table~\ref{tab:p2cross}). The \emph{test sample} is the 698,355 test swaps of the 1,428 fitted addresses that have test swaps (Tables~\ref{tab:p2} and~\ref{tab:p2gap}). All models are fitted on the stored training and validation rows. They are scored on exactly the same test swaps, so all comparisons in Table~\ref{tab:p2} use identical rows. The stored class gain and rule gain were reproduced exactly before anything else was computed.

\paragraph{Models and operators.} Table~\ref{tab:eqop} gives the three-class model's gain over the richer shared-response model on these rows, with its operator-clustered interval; resampling addresses, the 95\% interval is 0.098 to 0.137. The two-class model uses the original validated candidate ($\lambda_\alpha=3$, $\lambda_\Delta=3$); its six starts agree. The 3,849 fitted addresses form 1,677 operators, as defined in Appendix~\ref{app:dependence}. One operator holds 23\% of the test sample, the 698,355 test swaps of fitted addresses; withheld addresses' swaps are not in this denominator.

\paragraph{Fixed choices in the follow-ups.} In the second follow-up, gap regions, the rule's own thresholds as category boundaries, and the reading rule for offsetting responses were fixed in advance; a region or class cell is reported only with at least 1,000 weighted swaps and 20 operators, which all cells of Table~\ref{tab:p2gap} meet. Prior size is the median log USD size of an address's previous swaps in the pool, at most the 20 most recent, strictly earlier in block and transaction order; it adds about 0.001 nats to each model and leaves the classes unchanged (adjusted Rand index 0.999).

Table~\ref{tab:p2cross} cross-tabulates classes and rule groups.

\begin{table}[htbp]
\centering\small
\caption{WETH/USDT 0.01\%: the fitted population, all 3,849 fitted addresses, by most probable latent class and gap-closing rule group, both computed on the fitting period. Classes A to C as in Table~\ref{tab:responses}; A$'$ is the two-class model's class with the more negative gap response.}
\label{tab:p2cross}
\begin{tabular}{@{}llrrr@{}}
\toprule
Model & Class & Unmarked & Marked & Total\\
\midrule
$K{=}3$ & A & 135 & 433 & 568\\
 & B & 3,004 & 18 & 3,022\\
 & C & 259 & 0 & 259\\
\midrule
$K{=}2$ & A$'$ & 260 & 435 & 695\\
 & B$'$ & 3,138 & 16 & 3,154\\
\midrule
Total & & 3,398 & 451 & 3,849\\
\bottomrule
\end{tabular}
\end{table}

\paragraph{Class C analyses.} Two exploratory analyses describe what accompanies class C's response to the gap. Both use the 1,439,610 fitting-period swaps of fitted addresses in WETH/USDT 0.01\% that were used to fit the model (subsampled to at most 500 swaps per address and calendar month; Appendix~\ref{app:rules}). Neither was specified before the data were examined, and neither is evaluated on the test period. Both use the \emph{gap spread}: a class's membership-weighted share of swaps that buy ETH when the price gap is at least 5 basis points, minus that share when the gap is at most $-$5 basis points. Over all fitting-period swaps it is $-$0.68 for class A and $+$0.71 for class C.

\emph{Preceding price movement.} Once swaps are grouped by the pool's own price movement since the lagged state, class C's spread shrinks to a fraction of its overall value, while class A's keeps its sign. The groups combine the direction of the movement with its size relative to the median absolute movement of 3.7 basis points. In the four groups with a movement, class C's spread lies between $+$0.18 and $+$0.29. After no change in the pool's price or active liquidity, which holds 9.5\% of class C weight, it is $-$0.29. Class A's spread lies between $-$0.62 and $-$0.98 in all five groups.

Both classes lean against the pool's own recent movement, class C more strongly. After a large movement, it buys ETH in 90\% of its membership weight when the pool price has fallen and in 11\% when it has risen; for class A the shares are 72\% and 39\%. A further 395 swaps with an unchanged price but changed active liquidity have too little support and are not shown.

\emph{Liquidity and transaction structure.} The \emph{opposition}, class C's spread minus class A's, is 1.39 over all fitting-period swaps. It changes little across the terciles of five pre-swap liquidity measures, for all swaps and for single-swap transactions (Table~\ref{tab:classc_liq}). A different stratification uses the change in the pool's price impact between the lagged state and the state just before the swap (table note). In its middle tercile, where the change is close to zero, the opposition is smaller and class C's spread is close to zero.

\begin{table}[htbp]
\centering\small
\caption{WETH/USDT 0.01\%, fitting-period swaps (exploratory): the opposition, class C's gap spread minus class A's, by tercile of five pre-swap liquidity measures (upper panel) and of the change in price impact (lower row). Over all fitting-period swaps it is 1.39. ``Single-swap transactions'': the swap is the only observed Uniswap~v3 swap in its transaction. Every cell meets the support rule (at least 1,000 membership-weighted swaps and 20 operators with membership above one half).\\ $^{a}$Change in the pool's price impact for a USD 50,000 reference trade (mean of buy and sell sides, in logs) between the lagged state and the state just before the swap; a property of the pool's liquidity, not of the swap's execution. In its middle tercile class C's spread is $+$0.02 (all swaps) and $+$0.08 (single-swap transactions).}
\label{tab:classc_liq}
\begin{tabular}{@{}lcccccc@{}}
\toprule
 & \multicolumn{3}{c}{All swaps} & \multicolumn{3}{c}{Single-swap transactions}\\
\cmidrule(lr){2-4}\cmidrule(lr){5-7}
Stratifying measure & Low & Middle & High & Low & Middle & High\\
\midrule
Active liquidity & 1.34 & 1.41 & 1.42 & 1.39 & 1.45 & 1.45\\
Distance from pool price to nearest initialized tick & 1.38 & 1.38 & 1.39 & 1.42 & 1.42 & 1.44\\
Depth within 25 bp, both sides & 1.34 & 1.42 & 1.42 & 1.39 & 1.46 & 1.45\\
Buy-to-sell asymmetry of that depth & 1.39 & 1.38 & 1.37 & 1.42 & 1.44 & 1.42\\
Share of that depth within 5 bp & 1.38 & 1.38 & 1.39 & 1.42 & 1.43 & 1.43\\
\midrule
Change in price impact$^{a}$ & 1.30 & 0.97 & 1.34 & 1.34 & 1.04 & 1.37\\
\bottomrule
\end{tabular}
\end{table}

\section{Dependence between pools and robustness}\label{app:dependence}
\paragraph{Operators.} An operator merges the addresses whose main destination contract in the fitting period is the same non-public contract. The grouping rests on observed trading, not on verified ownership. In the development pool, all 1,148 fitted addresses form 686 operators. Clustering by operator leaves $D$ unchanged and lowers its bound, which stays positive (Tables~\ref{tab:main} and~\ref{tab:eqop}). Refitting with the operator, rather than the address, as the identity gives a gain of 0.154 with lower bound 0.056. In WETH/USDT 0.01\% the 95\% interval for $D$ widens (Table~\ref{tab:p2}). All four pools with a class model have operator-clustered intervals, and none includes zero (Table~\ref{tab:eqop}). In WETH/USDT 0.05\% and WETH/USDT 0.30\% they were computed later, on the same test rows with the frozen models (Appendix~\ref{app:status}).

\paragraph{Equal-operator gains.} Table~\ref{tab:eqop} reports the equal-operator gain, which averages each operator's mean per-swap gain with equal weight per operator, for the full test period in each pool with a class model. These are post hoc sensitivity calculations on the stored test rows with the frozen V1 models, not part of the pre-specified evaluation protocol (dates in Appendix~\ref{app:status} and the table note). Section~\ref{sec:replication} gives the readings.

\paragraph{Overlap.} The overlap counts use the test-period swaps of fitted addresses in all five pools, with all swaps and no subsampling. They include USDC/WETH 0.30\%, although no class model was scored there. Of 1.11 million distinct such transactions, 2.6\% appear in more than one pool. In each pool, between 94\% and 100\% of these swaps belong to addresses that also have test swaps in another pool; the largest pairwise overlap is 668 addresses, between the two low-fee WETH/USDT pools. Among addresses fitted in both, 91\% and 88\% of the development pool's class A are in the corresponding class of WETH/USDT 0.05\% and WETH/USDT 0.01\%.

\paragraph{Other checks.} Table~\ref{tab:otherchecks} collects three further checks. Gains on withheld addresses are per test swap and pooled over swaps, computed on withheld addresses that have test swaps, in the four pools with a selected model.

\begin{table}[htbp]
\centering\small
\caption{Other checks of the direction gain $D$ (nats per test swap).}
\label{tab:otherchecks}
\begin{tabular}{@{}llc@{}}
\toprule
Check & Pool & Result\\
\midrule
Omitting groups of state variables & USDC/WETH 0.05\% & $D$ between 0.103 and 0.108\\
\addlinespace
Adding other pools' price gaps & WETH/USDT 0.05\% & $D$ from 0.098 to 0.092\\
\quad (pre-specified secondary analysis) & WETH/USDT 0.01\% & $D$ from 0.118 to 0.128\\
\addlinespace
Gain on withheld addresses & USDC/WETH 0.05\% & 0.123 (104 addresses)\\
 & WETH/USDT 0.05\% & 0.119 (201 addresses)\\
 & WETH/USDT 0.01\% & 0.093 (349 addresses)\\
 & WETH/USDT 0.30\% & 0.065 (48 addresses)\\
\bottomrule
\end{tabular}
\end{table}

The rule shares in Table~\ref{tab:main} have a paired interval only in WETH/USDT 0.01\%. Responses have not been compared across pools on a common range of the gap.

\paragraph{Timing of the price gap.} As a development diagnostic in WETH/USDT 0.01\%, we recomputed the gap closer to the swap's inclusion on training and validation swaps. The fitted three-class model was held fixed, with no refitting, scoring or test data. The recomputed gap alone accounts for little of the first class contrast: 0.27 weighting swaps equally and 0.28 weighting operators equally. Together with the exchange-return variables RS and RM it accounts for most of it: 0.90 and 0.87. Whether the contrast aligns more closely with the recomputed gap than with the original gap depends on the weighting: the share explained rises from 0.81 to 0.84 weighting swaps equally and falls from 0.80 to 0.79 weighting operators equally. We therefore assign no mechanism. Two reporting items of the diagnostic's protocol are incomplete: for one algebraic check only the largest residual was saved, and numerical rank was not reported separately.

\FloatBarrier

\FloatBarrier
\bibliographystyle{chicago}
\bibliography{ref}

\end{document}